\pdfoutput=1
\documentclass[nolineno,a4paper,USenglish,cleveref,autoref,thm-restate]{socg-lipics-v2021}

\usepackage{bm}
\usepackage{tikz}
\usepackage{array,booktabs}

\definecolor{figOrange}{HTML}{E69F00}
\definecolor{figBlue}{HTML}{0072B2}
\definecolor{figGreen}{HTML}{009E73}
\definecolor{figPurple}{HTML}{CC79A7}

\hideLIPIcs

\title{Improved Bounds for Two Unit Disk Covering Problems}
\titlerunning{Bounds for Two Unit Disk Covering Problems}
\author{Shuya Bundo}{E9Technologies Inc., Japan}{s.bundo@e9tech.com}{https://orcid.org/0009-0000-3131-107X}{}
\author{Takuto Nakai}{Independent Researcher}{takutoyakke@gmail.com}{}{}
\authorrunning{S. Bundo and T. Nakai}
\Copyright{Shuya Bundo and Takuto Nakai}
\supplementdetails[subcategory={Source Code}]{Software}{https://doi.org/10.5281/zenodo.24749021}
\acknowledgements{We thank evima, who runs the Discord server ``evima Lab Secret Base'',
for helpful discussions and comments on the 44-point configuration that initiated this work.
We also thank Ryuhei Uehara for clarifying the status of the earlier lower-bound proof,
and Sandro M. Roch for his question at EuroCG 2026, which prompted us to investigate
whether the upper-bound construction could be adapted to exact covering.}

\begin{document}
\maketitle

\begin{abstract}
We improve the known bounds for two problems of covering finite point sets in the plane by open unit disks.
Let $\sigma$ and $\widehat{\sigma}$ be the largest integers $n$ such that every $n$-point set
can be covered by pairwise disjoint unit disks and, respectively, by unit disks covering each point exactly once.
We prove $12\le\sigma\le42$ and $18\le\widehat{\sigma}\le137$.
Previously, $\sigma\le49$ and $17\le\widehat{\sigma}\le656$ were known,
and $\sigma\le43$ was shown in a recent extended abstract.
The bound $\sigma\ge12$ had been claimed, but the published argument relies on an incorrect numerical estimate.
The upper bounds are witnessed by a 43-point and a 138-point configuration,
designed using contact conditions on the four points of a lattice cell and verified non-coverable by exact computation.
For the lower bounds, we strengthen Inaba's argument, which shows by an area estimate
that any ten points are covered by some translate of the densest packing.
We replace area by nonnegative weights:
the relative positions of a closest pair are split into finitely many cases,
each with weights found by linear programming and verified in integer arithmetic.
\end{abstract}

\section{Introduction}
\label{sec:introduction}

In 2008, Inaba \cite{Inaba2008TenDots} posed the problem of proving that any ten points in the plane
can be covered by pairwise disjoint unit disks,
gave a solution using the probabilistic method,
and asked for the largest number of points for which such a covering is always possible \cite{Inaba2008TenDotsAnswer}.
Chun--Kipp--Roch \cite{ChunKippRoch2025ExactCoveringUnitDisks} studied a relaxation,
the exact covering problem, in which the disks may intersect but each point must belong to exactly one disk.
We write $\sigma$ and $\widehat{\sigma}$ for the largest numbers of points for which a covering by pairwise disjoint unit disks
and, respectively, an exact cover are always possible (precise definitions in Section~\ref{sec:preliminaries}).
Since a covering by pairwise disjoint disks is an exact cover, $\sigma\le\widehat{\sigma}$,
and Inaba's result gives $\sigma\ge10$.

For covering by pairwise disjoint unit disks, Aloupis--Hearn--Iwasawa--Uehara
\cite{AloupisHearnIwasawaUehara2012CoveringPointsDisjointUnitDisks}
constructed a non-coverable 50-point configuration, proving $\sigma\le49$,
and reported a non-coverable 45-point configuration based on a numerical search, without a rigorous proof.
Recently, Nakai--Bundo \cite{NakaiBundo2026Configuration44} gave a 44-point configuration verified by exact computation,
proving $\sigma\le43$.
For the lower bound, Aloupis--Hearn--Iwasawa--Uehara outlined a proof of $\sigma\ge12$.\footnote{%
Winkler~\cite{Winkler2010SolutionsSources} mentioned extending Inaba's result to eleven or twelve points without proof,
and the authors of \cite{AloupisHearnIwasawaUehara2012CoveringPointsDisjointUnitDisks} stated that this remained unsettled.}
However, the numerical estimate in that outline is incorrect,
and the argument establishes only $\sigma\ge11$ (Section~\ref{sec:disjoint-lower}).
For exact covering, Chun--Kipp--Roch \cite{ChunKippRoch2025ExactCoveringUnitDisks}
proved that every 17-point set admits an exact cover and constructed a 657-point set that does not,
giving $17\le\widehat{\sigma}\le656$.

We construct a 43-point configuration that cannot be covered by pairwise disjoint unit disks
and a 138-point configuration that admits no exact cover;
the 43-point configuration comes from the same local square observation as that of \cite{NakaiBundo2026Configuration44}
and is verified by the same procedure with one added rule (Section~\ref{sec:disjoint-upper}).\footnote{%
The extended abstract \cite{NakaiBundo2026Configuration44} is a preliminary version of this work and reported $\sigma\le43$
with a 44-point configuration; the configuration is improved to 43 points here, and the lower bounds and the exact-covering results are new.}
We also prove that every 12-point set can be covered by pairwise disjoint unit disks, by an argument different from that of \cite{AloupisHearnIwasawaUehara2012CoveringPointsDisjointUnitDisks},
and that every 18-point set admits an exact cover.
Thus (Table~\ref{tab:results})
\[
  12\le\sigma\le42,\qquad 18\le\widehat{\sigma}\le137.
\]

\begin{table}[htbp]
  \centering
  \small
  \caption{The four results. Running times are on a laptop with an Apple M5 Pro.}
  \label{tab:results}
  \setlength{\tabcolsep}{4pt}
  \begin{tabular}{@{}l>{\raggedright\arraybackslash}p{2.0cm}>{\raggedright\arraybackslash}p{5.2cm}>{\raggedright\arraybackslash}p{3.3cm}@{}}
    \toprule
    Result & Previous & Method & Verification \\
    \midrule
    $\sigma\le42$ (Thm.~\ref{thm:disjoint-upper}) & $\sigma\le49$ \cite{AloupisHearnIwasawaUehara2012CoveringPointsDisjointUnitDisks}; $\sigma\le43$ \cite{NakaiBundo2026Configuration44} &
      43-point set from a contact configuration; one-disk candidate sets, centers by rectangle subdivision &
      CGAL exact circular kernel, 64-bit integers; 7\,s \\
    \addlinespace
    $\widehat{\sigma}\le137$ (Thm.~\ref{thm:exact-upper}) & $\widehat{\sigma}\le656$ \cite{ChunKippRoch2025ExactCoveringUnitDisks} &
      138-point set from a contact configuration; one-disk lattice patterns, exact-cover search &
      SageMath real algebraic numbers; 16\,s \\
    \addlinespace
    $\sigma\ge12$ (Thm.~\ref{thm:disjoint-lower}) & $\sigma\ge11$ \cite{AloupisHearnIwasawaUehara2012CoveringPointsDisjointUnitDisks} (corrected) &
      translates of the densest packing; weighted certificate for 37 neighborhoods &
      integer convolution; 51\,s \\
    \addlinespace
    $\widehat{\sigma}\ge18$ (Thm.~\ref{thm:exact-lower}) & $\widehat{\sigma}\ge17$ \cite{ChunKippRoch2025ExactCoveringUnitDisks} &
      lattice disks of radius $38/37$ with two forbidden regions; weighted certificate for 109 neighborhoods &
      integer convolution; 20\,min \\
    \bottomrule
  \end{tabular}
\end{table}

Both upper bounds follow the same strategy (Section~\ref{sec:upper-bounds}).
The counterexamples are built from points arranged on a square lattice.
A contact configuration in which the four points of one lattice cell are assigned to three disks, with the points on the circles,
gives the threshold spacing at which this assignment becomes impossible;
a smaller spacing obstructs the assignment, but a spacing that is too small lets a few disks cover the whole set,
so we take the spacing at or just below the threshold.
Non-coverability of the finite set is then decided exactly by enumerating the point sets that a single disk can cover.

Both lower bounds are proved by the same weighted estimate (Section~\ref{sec:lower-bounds}):
every 12-point set is covered by some translate of the densest lattice packing of unit disks,
and, after a reduction using \cite{ChunKippRoch2025ExactCoveringUnitDisks}, every 18-point set admits an exact cover consisting of a translate of a slightly overlapping lattice arrangement of unit disks
and a few extra disks.
In both cases, after a closest pair of the points is fixed, nonnegative weights on a grid of the torus,
found by linear programming and verified in integer arithmetic,
certify that the translations forbidden by the points do not exhaust the torus.

The code, inputs, and certificates are provided in the supplementary material, whose top-level README lists the files for each result.

\section{Preliminaries and Notation}
\label{sec:preliminaries}

We use open disks throughout:
$B(\bm p,r)=\{\bm x\in\mathbb R^2:\|\bm x-\bm p\|<r\}$ is the disk with center $\bm p$ and radius $r>0$.
A finite set $X\subset\mathbb R^2$ can be \emph{covered by pairwise disjoint unit disks} if there are finitely many pairwise disjoint
open unit disks whose union contains $X$.
An \emph{exact cover} of $X$ is a finite family of open unit disks such that every point of $X$ lies in exactly one of them;
the disks may intersect outside $X$.
Let $\sigma$ be the largest $n$ such that every $n$-point set can be covered by pairwise disjoint unit disks,
and $\widehat{\sigma}$ the largest $n$ such that every $n$-point set admits an exact cover;
in \cite{ChunKippRoch2025ExactCoveringUnitDisks} these are $\sigma_2$ and $\widehat{\sigma}_2$,
and the minimum size $k$ of a counterexample in \cite{AloupisHearnIwasawaUehara2012CoveringPointsDisjointUnitDisks} is $\sigma+1$.

\section{Finite Counterexamples Guided by Local Configurations}
\label{sec:upper-bounds}

\subsection{A 43-Point Configuration Not Coverable by Disjoint Unit Disks}
\label{sec:disjoint-upper}

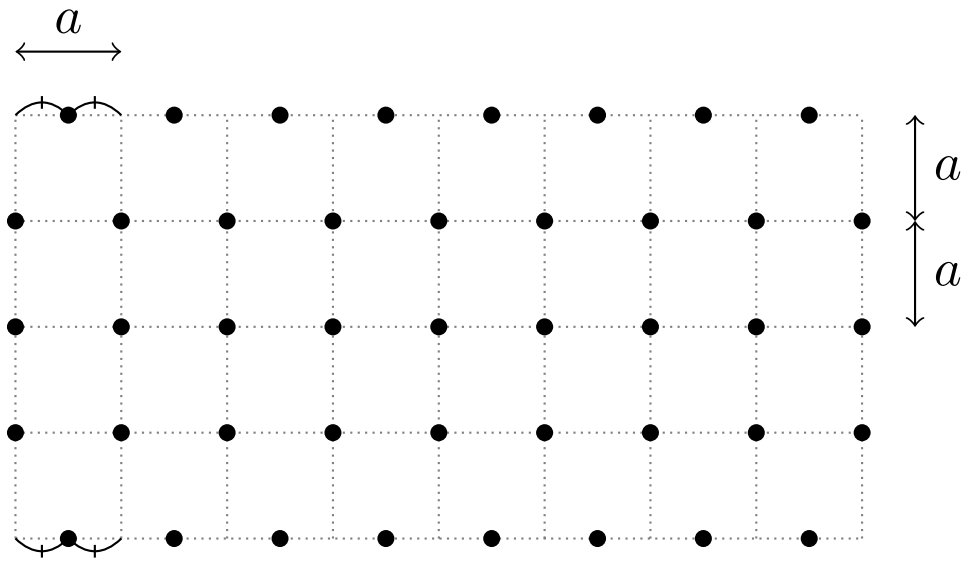
\begin{figure}[htbp]
  \centering
  \begin{tikzpicture}[x=0.7cm,y=0.7cm]
  \draw[step=1,densely dotted,black!50] (-4,-2) grid (4,2);

  \foreach \s in {-1,1} {
    \foreach \x in {-4,-3.5} {
      \draw (\x,2*\s)
        .. controls (\x+1/6,2.16*\s) and (\x+1/3,2.16*\s)
        .. (\x+0.5,2*\s);
      \draw (\x+0.25,2.06*\s) -- (\x+0.25,2.18*\s);
    }
  }

  \foreach \i in {-4,...,4} {
    \foreach \j in {-1,0,1} {
      \fill (\i,\j) circle (1.6pt);
    }
  }
  \foreach \i in {-4,...,3} {
    \foreach \j in {-2,2} {
      \fill (\i+0.5,\j) circle (1.6pt);
    }
  }

  \draw[<->] (-4,2.6) -- node[above] {$a$} (-3,2.6);
  \draw[<->] (4.5,0) -- node[right] {$a$} (4.5,1);
  \draw[<->] (4.5,1) -- node[right] {$a$} (4.5,2);
\end{tikzpicture}
  \caption{The 43-point set $P$ ($a=1/4$). Dotted lines show the grid of spacing $a$.}
  \label{fig:43-points}
\end{figure}

Place a rectangular array of square-lattice points with three rows, nine columns, and spacing $a=1/4$.
For each pair of adjacent points in the top and bottom rows of the array, add a point at perpendicular distance $a$
outward from their midpoint.
Let $P$ be the resulting 43-point set (Figure~\ref{fig:43-points}).

\begin{theorem}
\label{thm:disjoint-upper}
The point set $P$ cannot be covered by pairwise disjoint unit disks. In particular, $\sigma\le42$.
\end{theorem}

\begin{figure}[htbp]
  \centering
  \begin{tikzpicture}
  \begin{scope}[scale=2.5]
    \pgfmathsetmacro{\spacing}{0.2531}
    \begin{scope}
      \clip (-1.16,-0.64) rectangle (1.14,0.64);
      \foreach \x/\y/\col in {-1.07726388/-1.48770941/figGreen,
        0.19031347/0.05931386/figBlue,-1.78369895/0.38337303/figOrange} {
        \filldraw[fill=\col!25,draw=\col!80!black] (\x,\y) circle[radius=1];
      }
      \foreach \i in {-4,...,4} {
        \draw[densely dotted,black!35] (\i*\spacing,-\spacing) -- (\i*\spacing,\spacing);
      }
      \foreach \j in {-1,0,1} {
        \draw[densely dotted,black!35] (-4*\spacing,\j*\spacing) -- (4*\spacing,\j*\spacing);
      }
    \end{scope}
    \draw[semithick] (-4*\spacing,-\spacing) -- (-3*\spacing,-\spacing) --
      (-2.5*\spacing,-2*\spacing) -- (-3.5*\spacing,-2*\spacing) -- cycle;
    \foreach \i in {-4,...,4} {
      \foreach \j in {-1,0,1} {
        \fill[figBlue!80!black] (\i*\spacing,\j*\spacing) circle[radius=0.6pt];
      }
    }
    \foreach \i in {-4,...,3} {
      \foreach \j in {-2,2} {
        \fill[figBlue!80!black] (\i*\spacing+0.5*\spacing,\j*\spacing) circle[radius=0.6pt];
      }
    }
    \foreach \j in {-1,0,1} {
      \fill[figOrange!80!black] (-4*\spacing,\j*\spacing) circle[radius=0.6pt];
    }
    \fill[figOrange!80!black] (-3.5*\spacing,2*\spacing) circle[radius=0.6pt];
    \fill[figGreen!80!black] (-3.5*\spacing,-2*\spacing) circle[radius=0.6pt];
    \foreach \x/\y/\col in {-4/-1/figOrange,-3/-1/figBlue,-2.5/-2/figBlue,-3.5/-2/figGreen} {
      \fill[\col!80!black] (\x*\spacing,\y*\spacing) circle[radius=0.8pt];
    }
    \node[above left,font=\small,inner sep=2pt] at (-4*\spacing,-\spacing) {$\bm p_1$};
    \node[above right,font=\small,inner sep=2pt] at (-3*\spacing,-\spacing) {$\bm p_2$};
    \node[below left,font=\small,inner sep=2pt] at (-3.5*\spacing,-2*\spacing) {$\bm p_4$};
    \node[below right,font=\small,inner sep=2pt] at (-2.5*\spacing,-2*\spacing) {$\bm p_3$};
    \node at (0,-0.83) {$a=0.2531$};
  \end{scope}

  \pgfmathsetmacro{\side}{0.2526218617789674}
  \def\centers{-0.7733965550838346/0.6339225256957329/figOrange,
    -0.0610424397653615/-1.2349144426856279/figGreen,
    1.2012407927251562/0.3164208018612398/figBlue}

  \begin{scope}[xshift=4.45cm,yshift=0.65cm,scale=4.4]
    \begin{scope}
      \clip (-0.10,-0.36) rectangle (0.52,0.12);
      \foreach \x/\y/\col in \centers {
        \filldraw[fill=\col!25,draw=\col!80!black] (\x,\y) circle[radius=1];
      }
    \end{scope}
    \draw[semithick] (0,0) -- (\side,0) --
      (1.5*\side,-\side) -- (0.5*\side,-\side) -- cycle;
    \filldraw[fill=white,draw=figOrange!80!black,line width=0.5pt] (0,0) circle[radius=0.45pt] node[above left,text=black] {$\bm p_1$};
    \filldraw[fill=white,draw=figBlue!80!black,line width=0.5pt] (\side,0) circle[radius=0.45pt] node[above right,text=black] {$\bm p_2$};
    \filldraw[fill=white,draw=figGreen!80!black,line width=0.5pt] (0.5*\side,-\side) circle[radius=0.45pt] node[below left,text=black] {$\bm p_4$};
    \filldraw[fill=white,draw=figBlue!80!black,line width=0.5pt] (1.5*\side,-\side) circle[radius=0.45pt] node[below right,text=black] {$\bm p_3$};
  \end{scope}
  \node at (5.28,-2.075) {$a=s'$};
\end{tikzpicture}
  \caption{Left: a covering of the configuration of Figure~\ref{fig:43-points} with $a=0.2531$,
    with a parallelogram split among three disks.
    Right: the contact configuration with the same assignment ($a=s'$); all four vertices lie on circles,
    so the open disks do not cover them.}
  \label{fig:parallelogram-gap}
\end{figure}
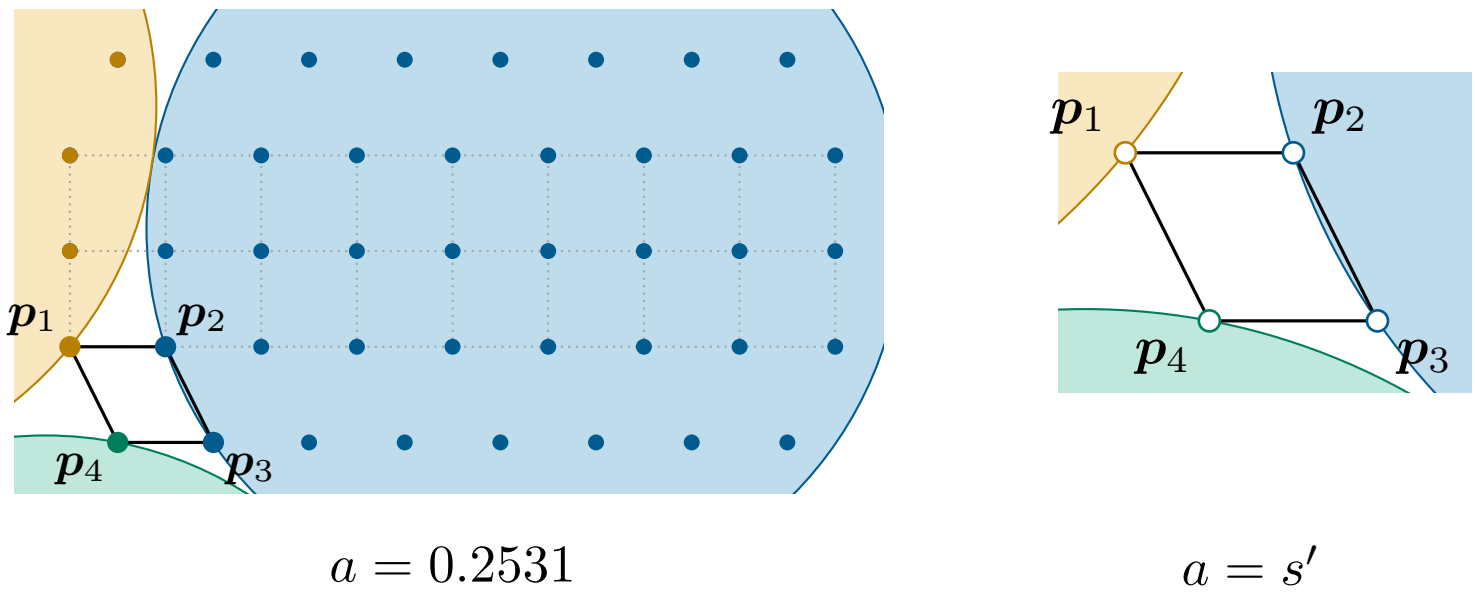

The spacing is guided by a local condition on one cell of the square lattice
\cite{NakaiBundo2026Configuration44}.%
\footnote{%
The geometric observation involving a small square and the resulting 44-point configuration are due to Nakai.
Bundo found the 43-point configuration of this paper based on that idea.}
Three mutually tangent unit disks leave a gap; the square with its two lower vertices on the
two lower circles and its two upper vertices on the upper circle (Figure~\ref{fig:square-gap}) has side $s=0.253141\ldots$,
where $\sqrt{s-s^2/4}+s+\sqrt{1-s^2/4}=\sqrt3$.
This $s$ is a threshold: a cell of side at most $s$ cannot have its four vertices split among three pairwise disjoint unit disks,
whereas a cell of side slightly larger than $s$ can (Appendix~\ref{app:square-threshold}).
At $a=0.2531$, just below $s$, the configuration is nevertheless coverable
(Figure~\ref{fig:parallelogram-gap}, left).
An enumeration at this spacing shows that every covering splits a parallelogram $\bm p_1\bm p_2\bm p_3\bm p_4$, formed by two adjacent added points and
the two adjacent points of the next row, with $\bm p_1$, $\bm p_4$, and $\{\bm p_2,\bm p_3\}$ in different disks.
This assignment has a threshold as well, namely the spacing $s'=0.252621\ldots$ of
the analogous contact configuration with $\bm p_2,\bm p_3$ on one circle and $\bm p_1,\bm p_4$ on the other two
(Figure~\ref{fig:parallelogram-gap}, right; Appendix~\ref{app:parallelogram-threshold}).
At $a=0.2526$, just below $s'$, the configuration is no longer coverable. We take the slightly smaller value $a=1/4$, which gives simple coordinates.
This local analysis is only a heuristic; Theorem~\ref{thm:disjoint-upper} is proved below
by an exhaustive verification over all assignments of points to disks.

\begin{figure}[htbp]
  \centering
  \begin{tikzpicture}
  \pgfmathsetmacro{\side}{0.253141857057387}
  \pgfmathsetmacro{\halfside}{\side/2}
  \pgfmathsetmacro{\bottom}{sqrt(\side-\side*\side/4)}
  \pgfmathsetmacro{\rootthree}{sqrt(3)}

  \begin{scope}[scale=0.9]
    \foreach \x/\y/\col in {-1/0/figOrange,1/0/figGreen,0/\rootthree/figBlue} {
      \filldraw[fill=\col!25,draw=\col!80!black] (\x,\y) circle[radius=1];
      \fill[\col!80!black] (\x,\y) circle[radius=0.7pt];
    }
    \draw[thin,densely dashed,black!70] (-1,0) -- (1,0) -- (0,{sqrt(3)}) -- cycle;
    \draw[black] (-1,0) -- node[left] {$1$} (-1,-1);
    \draw[semithick] (-\side/2,\bottom) rectangle (\side/2,\bottom+\side);
    \foreach \x/\col in {-\halfside/figOrange,\halfside/figGreen} {
      \filldraw[fill=white,draw=\col!80!black,line width=0.5pt] (\x,\bottom) circle[radius=1pt];
    }
    \foreach \x in {-\side/2,\side/2} {
      \filldraw[fill=white,draw=figBlue!80!black,line width=0.5pt] (\x,\bottom+\side) circle[radius=1pt];
    }
  \end{scope}

  \draw[-latex,black!60,line width=0.5pt] (2,0.8) -- (3.45,0.8);

  \begin{scope}[xshift=5.2cm,yshift=-1.2cm,scale=3.4]
    \begin{scope}
      \clip (-0.42,0.26) rectangle (0.42,0.94);
      \foreach \x/\y/\col in {-1/0/figOrange,1/0/figGreen,0/\rootthree/figBlue} {
        \filldraw[fill=\col!25,draw=\col!80!black] (\x,\y) circle[radius=1];
      }
    \end{scope}
    \draw[semithick] (-\side/2,\bottom) rectangle (\side/2,\bottom+\side);
    \foreach \x/\col in {-\halfside/figOrange,\halfside/figGreen} {
      \filldraw[fill=white,draw=\col!80!black,line width=0.5pt] (\x,\bottom) circle[radius=0.6pt];
      \filldraw[fill=white,draw=figBlue!80!black,line width=0.5pt] (\x,\bottom+\side) circle[radius=0.6pt];
    }
    \draw[<->] (0.23,\bottom) -- node[right] {$s$} (0.23,\bottom+\side);
  \end{scope}
\end{tikzpicture}
  \caption{A square with its four vertices on the three circles surrounding a gap. Right: an enlarged view.}
  \label{fig:square-gap}
\end{figure}
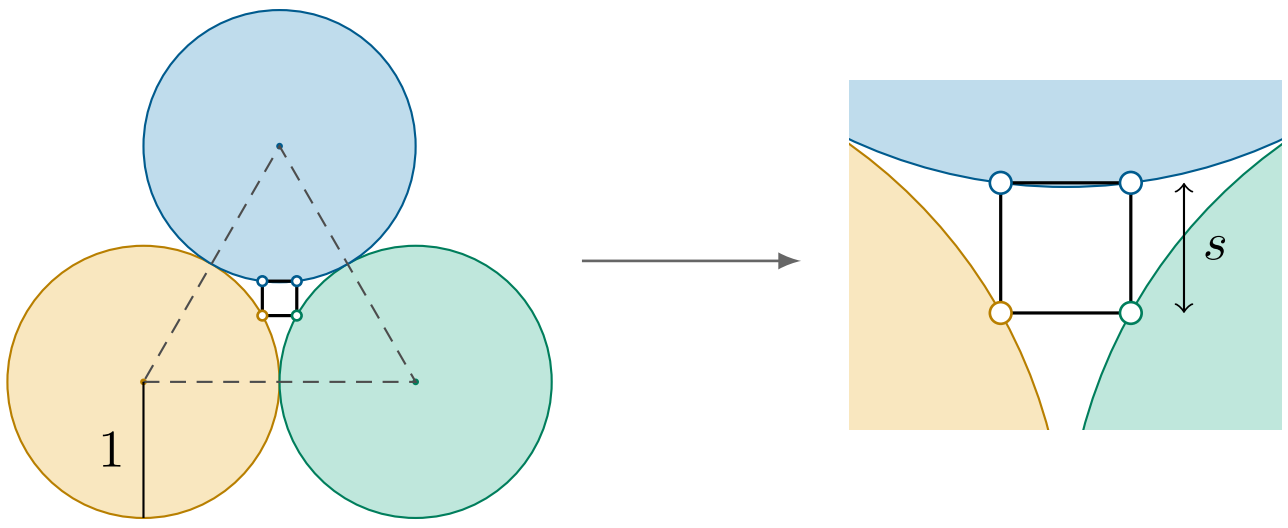

\paragraph*{Verification.}
Scale $P$ by $r=10^8$ so that all coordinates become integers, write $Q=rP\subset\mathbb Z^2$,
and consider coverings of $Q$ by open disks of radius $r$.
A covering by pairwise disjoint disks induces a partition $Q=Q_1\sqcup\cdots\sqcup Q_m$ into the nonempty sets
covered by the individual disks, whose centers $\bm c_i$ satisfy $\|\bm c_i-\bm p\|^2<r^2$ for every $\bm p$ in the $i$th part
and $\|\bm c_i-\bm c_j\|^2\ge4r^2$ for $i\ne j$.
We enumerate the sets that a single disk can cover, which are the candidates for the parts,
and then show for each partition of $Q$ into candidates that no such centers exist.
Both stages follow the procedure of Nakai--Bundo \cite{NakaiBundo2026Configuration44}, which combines the
circle-arrangement enumeration of Chun--Kipp--Roch \cite[Section~1.2]{ChunKippRoch2025ExactCoveringUnitDisks}
with the rectangle subdivision of Aloupis--Hearn--Iwasawa--Uehara
\cite{AloupisHearnIwasawaUehara2012CoveringPointsDisjointUnitDisks} in integer arithmetic.

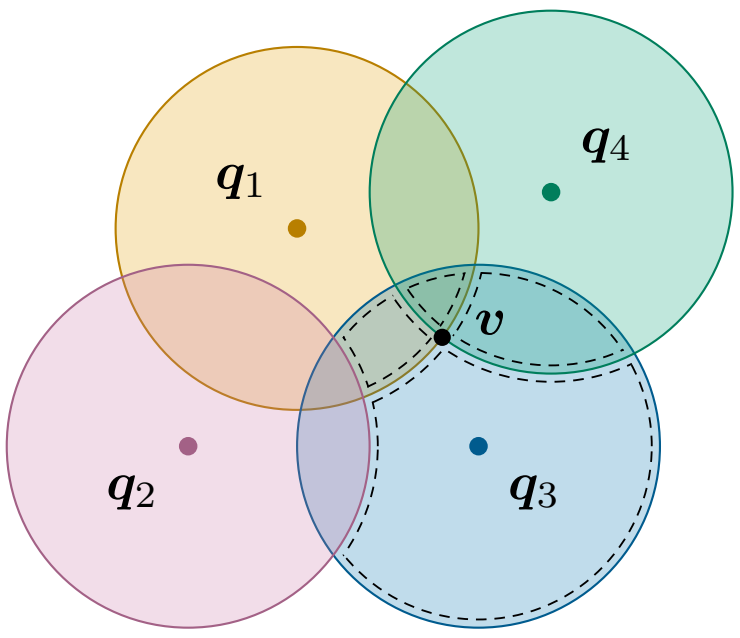
\begin{figure}[htbp]
  \centering
  \begin{tikzpicture}[scale=1.2]
  \def\R{1}
  \def\delta{0.04}
  \pgfmathsetmacro{\Rin}{\R-\delta}
  \pgfmathsetmacro{\Rout}{\R+\delta}

  \coordinate (O) at (0.4,2.2);
  \coordinate (B) at (1.4,1);
  \coordinate (G) at (1.8,2.4);
  \coordinate (P) at (-0.2,1);
  \coordinate (v) at (1.2,1.6);

  \def\xmin{-1.4}
  \def\ymin{-0.02}
  \def\xmax{2.82}
  \def\ymax{3.42}
  \clip (\xmin,\ymin) rectangle (\xmax,\ymax);

  \draw[draw=figOrange!80!black, fill=figOrange, fill opacity=0.25] (O) circle (\R);
  \draw[draw=figBlue!80!black, fill=figBlue, fill opacity=0.25] (B) circle (\R);
  \draw[draw=figGreen!80!black, fill=figGreen, fill opacity=0.25] (G) circle (\R);
  \draw[draw=figPurple!80!black, fill=figPurple, fill opacity=0.25] (P) circle (\R);
  \tikzset{hl/.style={draw=black, line width=0.7pt, dash pattern=on 2pt off 1.5pt, line cap=butt, line join=round}}

  \begin{scope}
    \clip (O) circle (\Rin);
    \clip (G) circle (\Rin);
    \clip (B) circle (\Rin);
    \pgfseteorule
    \clip (\xmin,\ymin) rectangle (\xmax,\ymax) (P) circle (\Rout);
    \pgfsetnonzerorule
    \draw[hl] (O) circle (\Rin);
    \draw[hl] (G) circle (\Rin);
    \draw[hl] (B) circle (\Rin);
    \draw[hl] (P) circle (\Rout);
  \end{scope}

  \begin{scope}
    \clip (G) circle (\Rin);
    \clip (B) circle (\Rin);
    \pgfseteorule
    \clip (\xmin,\ymin) rectangle (\xmax,\ymax) (O) circle (\Rout);
    \clip (\xmin,\ymin) rectangle (\xmax,\ymax) (P) circle (\Rout);
    \pgfsetnonzerorule
    \draw[hl] (G) circle (\Rin);
    \draw[hl] (B) circle (\Rin);
    \draw[hl] (O) circle (\Rout);
    \draw[hl] (P) circle (\Rout);
  \end{scope}

  \begin{scope}
    \clip (B) circle (\Rin);
    \pgfseteorule
    \clip (\xmin,\ymin) rectangle (\xmax,\ymax) (O) circle (\Rout);
    \clip (\xmin,\ymin) rectangle (\xmax,\ymax) (G) circle (\Rout);
    \clip (\xmin,\ymin) rectangle (\xmax,\ymax) (P) circle (\Rout);
    \pgfsetnonzerorule
    \draw[hl] (B) circle (\Rin);
    \draw[hl] (O) circle (\Rout);
    \draw[hl] (G) circle (\Rout);
    \draw[hl] (P) circle (\Rout);
  \end{scope}

  \begin{scope}
    \clip (O) circle (\Rin);
    \clip (B) circle (\Rin);
    \pgfseteorule
    \clip (\xmin,\ymin) rectangle (\xmax,\ymax) (G) circle (\Rout);
    \clip (\xmin,\ymin) rectangle (\xmax,\ymax) (P) circle (\Rout);
    \pgfsetnonzerorule
    \draw[hl] (O) circle (\Rin);
    \draw[hl] (B) circle (\Rin);
    \draw[hl] (G) circle (\Rout);
    \draw[hl] (P) circle (\Rout);
  \end{scope}

  \foreach \p/\col in {(O)/figOrange,(B)/figBlue,(G)/figGreen,(P)/figPurple}{
    \fill[\col!80!black] \p circle[radius=1.45pt];
  }
  \node[anchor=south east, xshift=-2pt, yshift=2pt] at (O) {$\bm q_1$};
  \node[anchor=north west, xshift=2pt, yshift=-2pt] at (B) {$\bm q_3$};
  \node[anchor=south west, xshift=2pt, yshift=2pt] at (G) {$\bm q_4$};
  \node[anchor=north east, xshift=-2pt, yshift=-2pt] at (P) {$\bm q_2$};
  \fill (v) circle[radius=1.35pt];
  \node[anchor=north west, xshift=2.5pt, yshift=8.5pt] at (v) {$\bm v$};
\end{tikzpicture}
  \caption{Disks of radius $r$ centered at the input points $\bm q_1,\ldots,\bm q_4$ (the example of \cite[Figure~3]{NakaiBundo2026Configuration44}).
    The intersection $\bm v$ lies on the circles centered at $\bm q_1,\bm q_4$,
    inside the disk centered at $\bm q_3$, and outside the disk centered at $\bm q_2$,
    so $I_{\bm v}=\{\bm q_3\}$ and $E_{\bm v}=\{\bm q_1,\bm q_4\}$.
    Disks centered in the four dashed regions around $\bm v$ cover the sets $I_{\bm v}\cup J$ with $J\subseteq E_{\bm v}$:
    $\{\bm q_3\}$, $\{\bm q_1,\bm q_3\}$, $\{\bm q_3,\bm q_4\}$, and $\{\bm q_1,\bm q_3,\bm q_4\}$.}
  \label{fig:circle-arrangement}
\end{figure}

A disk centered at $\bm c$ contains $\bm p$ if and only if $\bm c\in B(\bm p,r)$,
so the covered set is constant on each face, arc, and vertex of the arrangement of the circles of radius $r$
centered at the points of $Q$.
Let $V$ be the set of vertices of this arrangement, and for $\bm v\in V$ let
$I_{\bm v}$ and $E_{\bm v}$ be the sets of points of $Q$ at distance less than $r$ and exactly $r$ from $\bm v$.
Every circle meets another circle, so the closure of every face and every arc contains a vertex,
and by continuity every nonempty set covered by a disk has the form $I_{\bm v}\cup J$ with $J\subseteq E_{\bm v}$
(Figure~\ref{fig:circle-arrangement}).
Vertices have quadratic algebraic coordinates, so $I_{\bm v}$ and $E_{\bm v}$ are determined by exact comparisons.
The candidate family consists of all nonempty sets of this form over $\bm v\in V$.
It may contain sets that no disk realizes, which is harmless because the placement search below rejects them.
Knuth's Algorithm~X \cite{Knuth2000DancingLinks} enumerates all partitions of $Q$ into candidate sets; there are 90,493.

For each of these partitions, the $i$th center lies in the open set $\bigcap_{\bm p\in Q_i}B(\bm p,r)$,
hence in the closed rectangle $R_i=\bigcap_{\bm p\in Q_i}(\bm p+[-r,r]^2)$.
A branch of the search is rejected if
$\min_{\bm x\in R_i}\|\bm x-\bm p\|^2\ge r^2$ for some $\bm p\in Q_i$, since no center in $R_i$ covers $\bm p$,
or if $\max_{\bm x\in R_i,\,\bm y\in R_j}\|\bm x-\bm y\|^2<4r^2$ for some $i\ne j$, since the two disks then intersect;
for rectangles with integer corners, both tests are exact integer computations.
Otherwise, the integer points nearest to the rectangle midpoints are tried as centers, and if they do not form a covering,
a longest side is bisected at an integer position and both closed children are searched recursively.
We add one rule to the procedure of \cite{NakaiBundo2026Configuration44}:
if a corner $\bm w$ of some $R_i$ satisfies $\|\bm w-\bm p\|^2<r^2$ for every $\bm p\in Q_i$ and $\min_{\bm y\in R_j}\|\bm w-\bm y\|^2\ge4r^2$ for every $j\ne i$,
then $R_i$ is replaced by $\{\bm w\}$, since $\bm w$ can replace $\bm c_i$ in any covering with centers in the rectangles.
This rule avoids further bisections of $R_i$, each of which would repeat the search over the other rectangles;
it matters most at spacings near $s$ and $s'$, where rectangles are bisected many times.
A branch whose rectangles all have sides at most one is reported as inconclusive, not rejected
(a larger $r$ makes this cutoff finer),
and non-coverability is certified only if every branch of every partition is rejected.

With $r=10^8$, all 90,493 partitions were rejected, with none inconclusive, which proves Theorem~\ref{thm:disjoint-upper}.
All comparisons are exact: with $Q$ placed in $[-r,r]^2$, the rectangles lie in $[-2r,2r]^2$,
so the squared distances involved are at most $32r^2<2^{63}$, within the range of 64-bit integers.

\subsection{A 138-Point Configuration with No Exact Cover}
\label{sec:exact-upper}

\begin{figure}[htbp]
  \centering
  \input{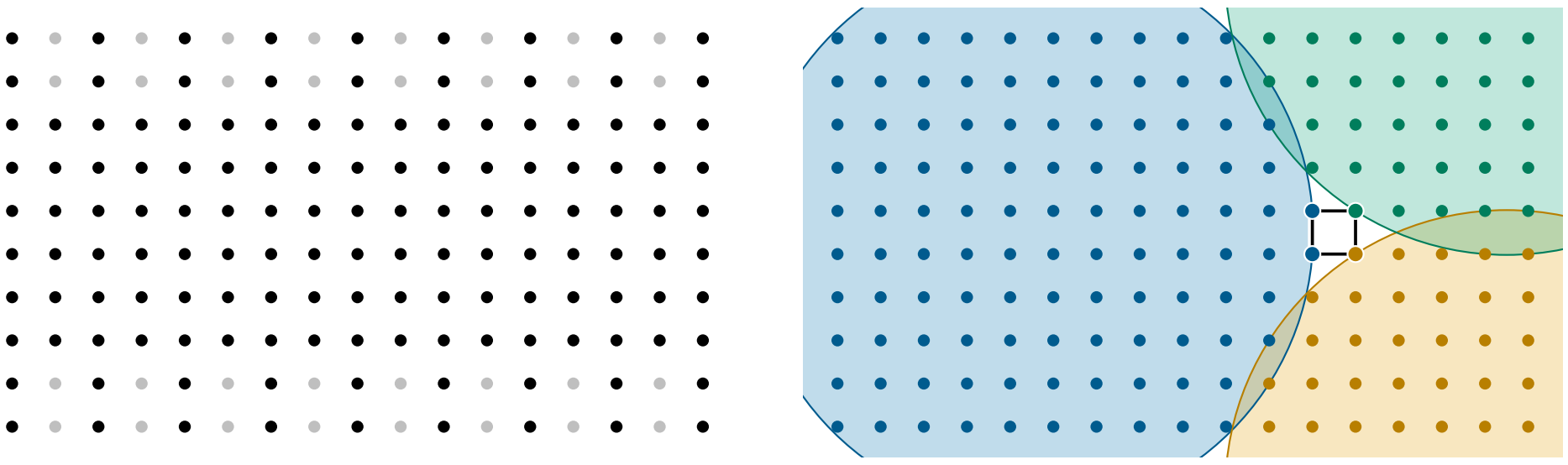}
\begin{tikzpicture}
  \begin{scope}[x=0.34cm,y=0.34cm]
    \foreach \i in {0,...,16} {
      \foreach \j in {0,...,9} {
        \pgfmathtruncatemacro{\removed}{mod(\i,2)==1 && (\j<2 || \j>7)}
        \ifnum\removed=1
          \fill[black!25] (\i,\j) circle[radius=1.35pt];
        \else
          \fill (\i,\j) circle[radius=1.35pt];
        \fi
      }
    }
    \node[font=\small,align=center,anchor=north] at (8,-1)
      {(a) 138-point configuration\\$a=\widehat s$};
  \end{scope}

  \begin{scope}[xshift=6.5cm,x=0.34cm,y=0.34cm]
    \begin{scope}
      \clip (-0.8,-0.7) rectangle (16.8,9.7);
      \foreach \x/\y/\col in \exactFiniteCenters {
        \fill[fill=\col,fill opacity=0.25] (\x,\y) circle[radius=\exactFiniteRadius];
      }
      \foreach \x/\y/\col in \exactFiniteCenters {
        \draw[\col!80!black] (\x,\y) circle[radius=\exactFiniteRadius];
      }
      \exactFinitePoints
    \end{scope}
    \draw[white,line width=2pt] (11,4) rectangle (12,5);
    \draw[black,line width=0.7pt] (11,4) rectangle (12,5);
    \foreach \x/\y/\col in {11/4/figBlue,11/5/figBlue,12/4/figOrange,12/5/figGreen} {
      \filldraw[fill=\col!80!black,draw=white,line width=0.4pt]
        (\x,\y) circle[radius=1.8pt];
    }
    \node[font=\small,align=center,anchor=north] at (8,-1)
      {(b) Covering all 170 points\\$1/a^2=85/2-10^{-3}$};
  \end{scope}
\end{tikzpicture}
  \caption{(a) The 138-point set $\widehat P$;
    light gray points are the 32 removed points.
    (b) An exact cover of all 170 points by three disks at a slightly larger spacing,
    colored by their covering disks; a cell with vertices in three colors is highlighted.}
  \label{fig:exact-upper-construction}
\end{figure}

As in Section~\ref{sec:disjoint-upper}, a local four-point configuration guides the choice of lattice spacing.
Here disks may intersect, so the relevant objects are the sets of lattice points covered by a disk, which we call patterns,
and we ask at which spacings $a$ the four vertices of one cell of the square lattice can be split among three or more disks
with pairwise disjoint patterns.
The threshold is $\widehat s=\sqrt{2/85}=0.153392\ldots$:
at $a=\widehat s$ no such split exists (verified by an exact computation with the pattern enumeration below), hence none at any $a<\widehat s$, and at every $a>\widehat s$ one does (Appendix~\ref{app:cell-split}).
A split that appears just above $\widehat s$, the one at the cell highlighted in Figure~\ref{fig:exact-upper-construction}(b) ($1/a^2=85/2-10^{-3}$),
degenerates at $a=\widehat s$ to a contact configuration:
in lattice coordinates with the cell $[0,1]^2$, the circle centered at $(-13/2,1/2)$ passes through the vertices $(0,0)$ and $(0,1)$,
and those centered at $(9/2,-11/2)$ and $(9/2,13/2)$ pass through $(1,0)$ and $(1,1)$, respectively;
the three circles have unit radius exactly at $a=\widehat s$.

Searching rectangular square-lattice arrays at this spacing with the verification procedure below, we found a $10\times17$ array with no exact cover.
Starting from this array, we greedily removed points while no exact cover appeared,
preserving both mirror symmetries of the array.
This led to the following 138-point set $\widehat P$:
from each of the top two and bottom two rows, remove every second point, keeping both endpoints
(Figure~\ref{fig:exact-upper-construction}(a)).

\begin{theorem}
\label{thm:exact-upper}
The set $\widehat P$ admits no exact cover by unit disks. In particular, $\widehat{\sigma}\le137$.
\end{theorem}

Removing any single point from $\widehat P$ yields a set with an exact cover (verified in the supplementary material).
At the slightly larger spacing $a$ with $1/a^2=85/2-10^{-3}$, even the full $10\times17$ array admits an exact cover
by three disks, found by the verification procedure below (Figure~\ref{fig:exact-upper-construction}(b)).
The local analysis is only a heuristic for choosing candidate spacings:
in a finite configuration, lattice points outside the set may be covered more than once,
so the patterns need not be disjoint on the infinite lattice.
The 138 points lie on ten closely spaced parallel lines, an idea proposed by
Roch~\cite[Section~4.4, p.~117]{Roch2026Arrangements} for reducing the upper bound.

\paragraph*{Verification.}
Scale $\widehat P$ by $r=\sqrt{85/2}$ so that all coordinates become integers, write $\widehat Q=r\widehat P\subset\mathbb Z^2$,
and consider coverings of $\widehat Q$ by open disks of radius $r$.
An exact cover partitions $\widehat Q$ into nonempty sets, each the intersection of $\widehat Q$ with one disk,
so it suffices to show that no such partition exists.
Conversely, since disks may intersect, every such partition is realized by one disk per part,
so no placement search as in Section~\ref{sec:disjoint-upper} is needed.
For a center $\bm c$, let $\Pi(\bm c)=\{\bm p\in\mathbb Z^2:\|\bm p-\bm c\|<r\}$.
Since $\Pi(\bm c+\bm z)=\Pi(\bm c)+\bm z$ for every integer vector $\bm z$, patterns that differ by an integer translation
may be identified, and it suffices to take $\bm c$ in the unit square $U=[0,1]^2$;
only lattice points at distance less than $r$ from $U$ can belong to $\Pi(\bm c)$.
The circles of radius $r$ centered at these points subdivide $U$ into faces, arcs, and vertices,
and $\Pi$ is constant on each of them.
For open disks, an arc and the adjacent face outside the circle give the same pattern,
so it suffices to compute $\Pi$ at one interior point of every face and at every vertex,
as in Nagy \cite[Algorithm 1 and Section 6]{Nagy2005DigitizationsDiscs}.
Coordinates are handled exactly as real algebraic numbers.
Nagy uses the symmetries of the lattice to restrict the center to a triangle, one eighth of $U$;
since patterns that differ by a rotation or reflection must be kept here, we use all of $U$.
This gives a family $\mathcal P$ of 432 basic patterns up to integer translation.
Translating them by all integer vectors and intersecting with $\widehat Q$ gives the family
\[
  \mathcal F=\{(\Pi+\bm z)\cap \widehat Q:\Pi\in\mathcal P,\ \bm z\in\mathbb Z^2\}\setminus\{\varnothing\}
\]
of 15,031 patterns, which is exactly the family of nonempty sets that a single disk induces on $\widehat Q$.
An Algorithm~X search found no subfamily of $\mathcal F$ partitioning $\widehat Q$, which proves Theorem~\ref{thm:exact-upper}.

\section{Lower Bounds from Periodic Configurations and Weighted Estimates}
\label{sec:lower-bounds}

Section~\ref{sec:disjoint-lower} shows that every twelve-point set is covered by some translate of the densest lattice packing of unit disks.
Section~\ref{sec:exact-lower} shows that, after a reduction using \cite{ChunKippRoch2025ExactCoveringUnitDisks} and a scaling of the eighteen points, some translate of the same lattice arrangement with the disks enlarged to radius $38/37$
covers four points selected there at most once and the remaining fourteen exactly once;
any of the four left uncovered then receives a disk of its own.
Section~\ref{sec:weights} describes how the weights used in both sections are found and verified.

\paragraph*{Notation.}
Both sections use arrangements of disks centered at the points of the triangular lattice
\[
  \bm e_1=(2,0),\qquad \bm e_2=(1,\sqrt3),\qquad
  \Lambda=\mathbb Z\bm e_1+\mathbb Z\bm e_2;
\]
with unit radius, this is the densest lattice packing of unit disks.
On the torus $T=\mathbb R^2/\Lambda$, define
$d_T(\bm p,\bm q)=\min_{\bm\lambda\in\Lambda}\|\bm p-\bm q+\bm\lambda\|$.
We use the same notation for a point in the plane and its image in $T$,
and likewise for a $\Lambda$-periodic set and its image.
For a positive integer $m$, let
\[
  \mathcal G_m=\left\{\frac{i\bm e_1+j\bm e_2}{m}:i,j\in\mathbb Z,\ 0\le i,j<m\right\}
\]
be a grid on $T$.
The points of $\Lambda/m$ are the vertices of a tiling of the plane by equilateral triangles of side $2/m$,
so the covering radius of $\Lambda/m$ is the circumradius $2/(\sqrt3m)$.

\subsection{Covering Twelve Points with Disjoint Unit Disks}
\label{sec:disjoint-lower}

\begin{theorem}
\label{thm:disjoint-lower}
Every set of twelve points in the plane can be covered by pairwise disjoint unit disks. In particular, $\sigma\ge12$.
\end{theorem}

\paragraph*{Reduction to translations and proof strategy.}
Let $S=\bigcup_{\bm\lambda\in\Lambda}B(\bm\lambda,1)$ be the densest lattice packing of unit disks
and $D=\mathbb R^2\setminus S$ its complement.
Since the disks of $S$ are pairwise disjoint, it suffices to cover the twelve points by a translate $S+\bm u$.
As $S=-S$, a point $\bm p$ lies in $S+\bm u$ if and only if $\bm u\notin D+\bm p$,
so, as in \cite[Observation~1]{AloupisHearnIwasawaUehara2012CoveringPointsDisjointUnitDisks}, it suffices to show that
\begin{equation}
  \bigcup_{\ell=1}^{12}(D+\bm p_\ell)\ne T
  \qquad\text{for all }\bm p_1,\ldots,\bm p_{12}\in T.
  \label{eq:uncovered-translations}
\end{equation}

Inaba \cite{Inaba2008TenDotsAnswer} used area: copies of $D$ whose total area is less than that of $T$ cannot cover it.
Instead of area, we use nonnegative weights placed on finitely many points of $T$; unlike area, the weights can be chosen according to the input points.
First fix a closest pair of the input points.
Placing weights only outside the two corresponding copies makes these copies capture zero weight.
The remaining ten points are at least the closest-pair distance from both points of the pair, which restricts the translations of their copies.
If each such copy captures less than $1/10$ of the total weight under this restriction, the twelve copies cannot cover $T$.

We cover the range of relative positions of the closest pair by finitely many neighborhoods and use linear programming to find weights valid throughout each neighborhood.
We also round the remaining translations to the nearest grid points and enlarge $D$ by the rounding distance to absorb the error,
so that finitely many bounds cover all translations.
Such weighted bounds are related to the duality of weighted covering and separation numbers
\cite{ArtsteinAvidanSlomka2015WeightedCovering}.

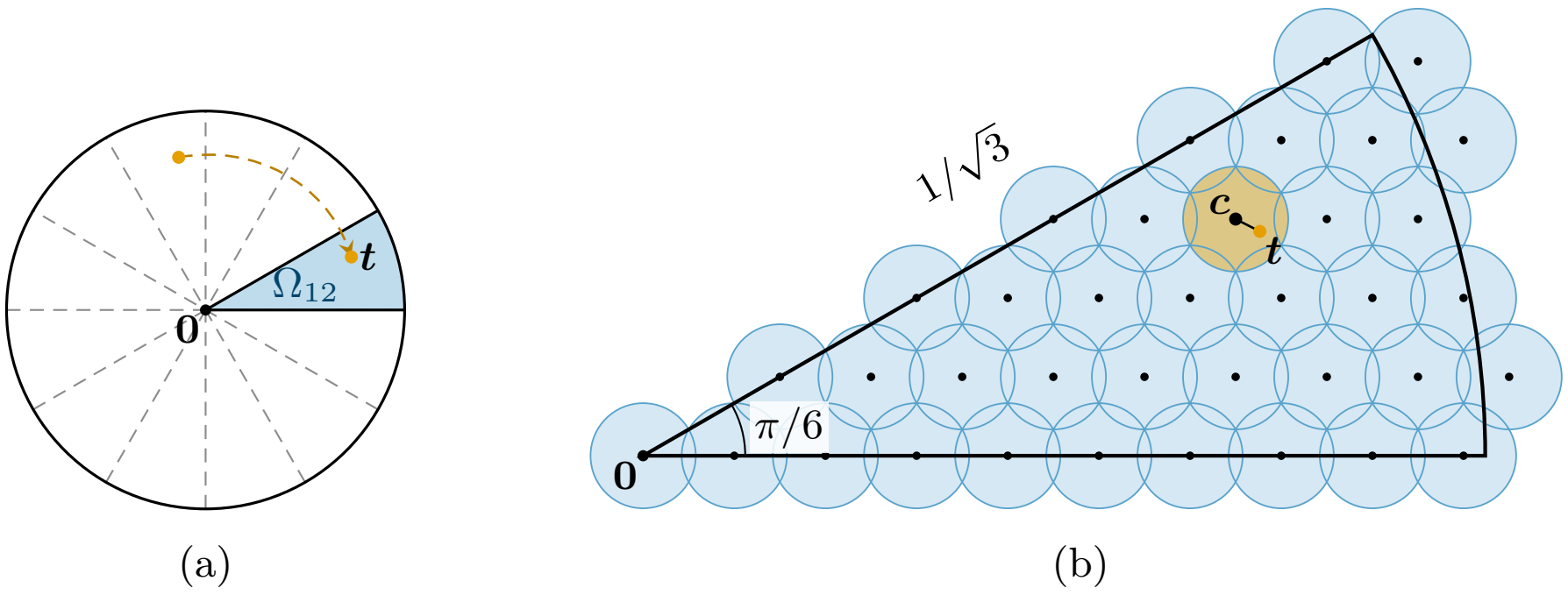
\begin{figure}[htbp]
  \centering
  \begin{tikzpicture}[font=\small]
  \pgfmathsetmacro{\Rk}{2/sqrt(12)}
  \pgfmathsetmacro{\rhoRadius}{97/(84*32)}

  \begin{scope}[xshift=1.7cm,yshift=-0.52cm,x=2.6cm,y=2.6cm]
    \fill[figBlue!25] (0,0) -- (\Rk,0) arc[start angle=0,end angle=30,radius=\Rk] -- cycle;
    \foreach \a in {0,30,...,150} {
      \draw[black!45,densely dashed,line width=0.4pt] (\a:-\Rk) -- (\a:\Rk);
    }
    \draw[line width=0.6pt] (0,0) circle[radius=\Rk];
    \draw[line width=0.6pt] (0,0) -- (0:\Rk) (0,0) -- (30:\Rk);
    \draw[figOrange!80!black,densely dashed,-stealth,line width=0.5pt] (100:0.45) to[bend left=40] (20:0.45);
    \fill[figOrange] (100:0.45) circle[radius=1.4pt];
    \fill[figOrange] (20:0.45) circle[radius=1.4pt];
    \node[anchor=west,inner sep=1.5pt] at (20:0.45) {$\bm t$};
    \fill (0,0) circle[radius=1.2pt];
    \node[anchor=north east,inner sep=1pt] at (0,0) {$\bm0$};
    \node[figBlue!60!black] at (14:0.3) {$\Omega_{12}$};
    \node[anchor=north] at (0,{-\Rk-0.057}) {(a)};
  \end{scope}

  \begin{scope}[xshift=5.0cm,yshift=-1.62cm,x=11cm,y=11cm]
    \begin{scope}
      \clip (-0.045,-0.045) rectangle (0.655,0.345);
      \foreach \i in {0,...,9} {
        \foreach \j in {0,...,\i} {
          \pgfmathtruncatemacro{\inset}{12*(\i*\i+\i*\j+\j*\j)<=1156}
          \ifnum\inset=1
            \fill[figBlue!16] ({(2*\i+\j)/32},{\j*sqrt(3)/32}) circle[radius=\rhoRadius];
          \fi
        }
      }
      \fill[figOrange,fill opacity=0.45] ({13/32},{3*sqrt(3)/32}) circle[radius=\rhoRadius];
      \foreach \i in {0,...,9} {
        \foreach \j in {0,...,\i} {
          \pgfmathtruncatemacro{\inset}{12*(\i*\i+\i*\j+\j*\j)<=1156}
          \ifnum\inset=1
            \draw[figBlue!65,line width=0.35pt] ({(2*\i+\j)/32},{\j*sqrt(3)/32}) circle[radius=\rhoRadius];
            \fill ({(2*\i+\j)/32},{\j*sqrt(3)/32}) circle[radius=0.9pt];
          \fi
        }
      }
    \end{scope}
    \draw[line width=0.8pt] (0,0) -- (\Rk,0) arc[start angle=0,end angle=30,radius=\Rk] -- cycle;
    \draw[line width=0.4pt] (0.07,0) arc[start angle=0,end angle=30,radius=0.07];
    \node[anchor=west,inner sep=1pt,fill=white,fill opacity=0.85,text opacity=1] at (15:0.075) {$\pi/6$};
    \node[anchor=south,inner sep=1.5pt,rotate=30] at ({\Rk/2*cos(30)+0.04*cos(120)},{\Rk/2*sin(30)+0.04*sin(120)}) {$1/\sqrt3$};
    \draw[line width=0.5pt] ({0.45*cos(20)},{0.45*sin(20)}) -- ({13/32},{3*sqrt(3)/32});
    \fill ({13/32},{3*sqrt(3)/32}) circle[radius=1.4pt];
    \node[anchor=south east,inner sep=1pt] at ({13/32},{3*sqrt(3)/32}) {$\bm c$};
    \fill[figOrange] ({0.45*cos(20)},{0.45*sin(20)}) circle[radius=1.4pt];
    \node[anchor=north west,inner sep=1pt] at ({0.45*cos(20)},{0.45*sin(20)}) {$\bm t$};
    \fill (0,0) circle[radius=1.2pt];
    \node[anchor=north east,inner sep=1pt] at (0,0) {$\bm0$};
    \node[anchor=north] at (0.3,-0.05) {(b)};
  \end{scope}
\end{tikzpicture}
  \caption{(a) The disk $\|\bm t\|\le1/\sqrt3$ with the six reflection axes of $\mathfrak G$;
    a closest-pair vector (orange) is moved into the shaded sector $\Omega_{12}$ by an element of $\mathfrak G$.
    (b) $\Omega_{12}$ with the 37 centers of $\mathcal C_{12}$ for $L=32$ and their $\rho$-neighborhoods, which cover $\Omega_{12}$;
    the weights chosen for a center $\bm c$ serve every $\bm t$ within distance $\rho$ of $\bm c$.}
  \label{fig:center-sets}
\end{figure}

\paragraph*{Normalizing a closest pair.}
Let $\delta=\min_{i<j}d_T(\bm p_i,\bm p_j)$.
The disks of radius $\delta/2$ centered at the $\bm p_i$ and at their lattice translates are pairwise disjoint,
so the planar disk-packing density bound $\pi/(2\sqrt3)$ \cite{ChangWang2010Thue},
applied to a fundamental region of area $2\sqrt3$, gives $12\pi(\delta/2)^2\le\pi$, that is, $\delta\le1/\sqrt3$.
Let $\mathfrak G$ be the group of rotations and reflections of the plane that fix $\Lambda$ and the origin:
the dihedral group of order 12,
whose reflection axes are the lines through the origin at angles $j\pi/6$ (Figure~\ref{fig:center-sets}(a)).
Since $D$ is $\mathfrak G$-invariant, translating all points or applying an element of $\mathfrak G$ does not change whether \eqref{eq:uncovered-translations} holds.
We may therefore relabel the points and use these isometries to take a closest pair to be $\bm p_1=\bm0,\bm p_2=\bm t$,
where $\|\bm t\|=d_T(\bm t,\bm0)=\delta$ and
\[
  \bm t\in\Omega_{12}:=\left\{(x,y)\in\mathbb R^2:\|(x,y)\|\le\frac1{\sqrt3},\ 0\le\sqrt3\,y\le x\right\}.
\]
The translation vector $\bm s=\bm p_\ell$ ($\ell\ge3$) of each remaining copy satisfies
\begin{equation}
  d_T(\bm s,\bm0)\ge\delta,\qquad d_T(\bm s,\bm t)\ge\delta.
  \label{eq:shortest-pair-conditions}
\end{equation}

\paragraph*{Reduction to 37 neighborhoods.}
Set $L=32$ and $\rho=97/(84L)$.
The number $97/84$ slightly exceeds $2/\sqrt3$, so $\rho$ exceeds the covering radius of $\Lambda/L$ and is rational, as the integer verification in Section~\ref{sec:weights} requires.
We use the center set
\begin{equation}
  \mathcal C_{12}=\left\{\frac{i\bm e_1+j\bm e_2}{L}:
    i,j\in\mathbb Z,\ 0\le j\le i,\ 12(i^2+ij+j^2)\le(L+2)^2\right\}.
  \label{eq:disjoint-covering-centers}
\end{equation}
This set has 37 points, and their $\rho$-neighborhoods cover $\Omega_{12}$ (Figure~\ref{fig:center-sets}(b)).
Indeed, the reflections in the lines through the origin at angles $0$ and $\pi/6$ preserve $\Lambda/L$,
and reflecting a point on the far side of such a line from $\bm t$ does not increase its distance to $\bm t$,
so repeated reflections move a grid point nearest to $\bm t$ into the sector $0\le\sqrt3\,y\le x$.
Hence some $\bm c=(i\bm e_1+j\bm e_2)/L$ with $0\le j\le i$ satisfies $\|\bm t-\bm c\|\le2/(\sqrt3L)<\rho$,
and then $\|\bm c\|\le\|\bm t\|+\|\bm t-\bm c\|\le(L+2)/(\sqrt3L)$.
In lattice coordinates, this is the quadratic inequality in \eqref{eq:disjoint-covering-centers}.

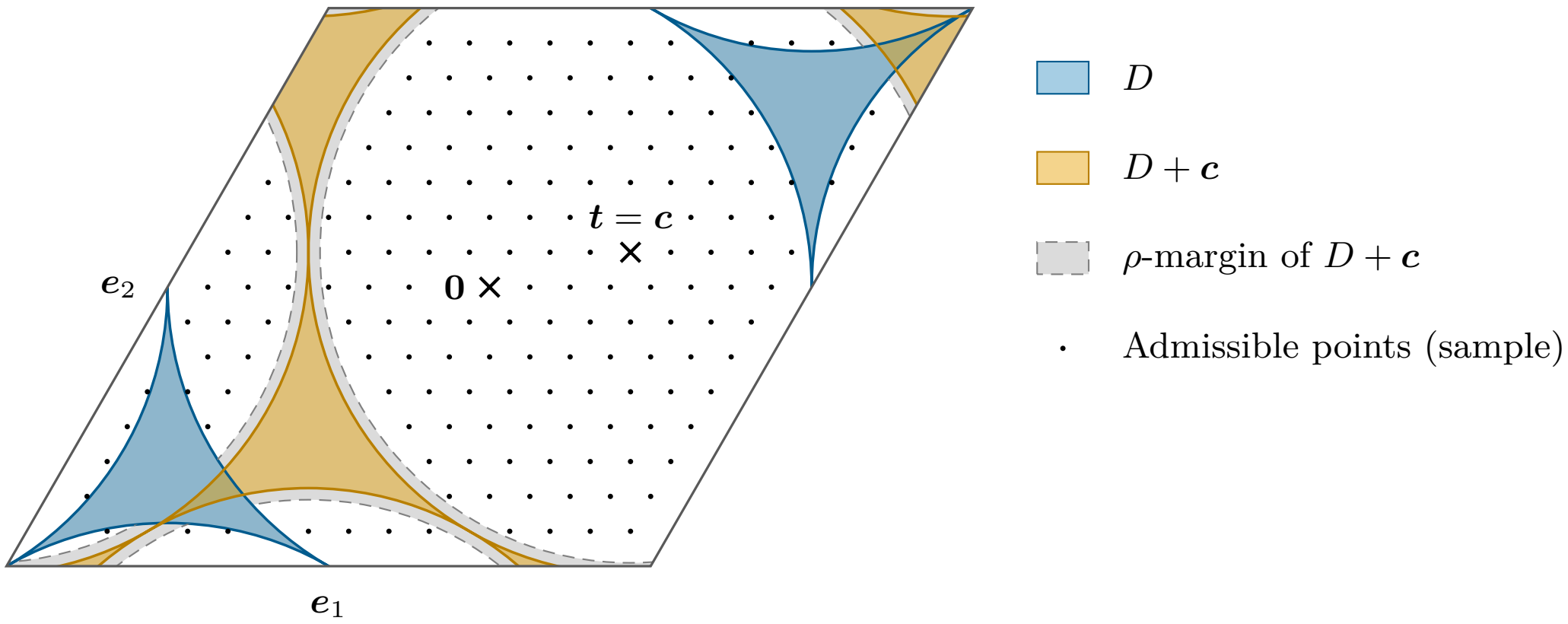
\begin{figure}[htbp]
  \centering
  \begin{tikzpicture}[x=2.8cm,y=2.8cm,font=\small]
  \pgfmathsetmacro{\rootthree}{sqrt(3)}
  \pgfmathsetmacro{\cx}{14/32}
  \pgfmathsetmacro{\cy}{2*sqrt(3)/32}
  \pgfmathsetmacro{\marginRadius}{97/2688}
  \pgfmathsetmacro{\innerRadius}{1-\marginRadius}
  \pgfmathsetmacro{\supportThreshold}{32^2*\innerRadius^2}

  \def\packingcircles#1#2#3{%
    ({#1},{#2}) circle[radius=#3]
    ({#1-2},{#2}) circle[radius=#3]
    ({#1+2},{#2}) circle[radius=#3]
    ({#1-1},{#2-\rootthree}) circle[radius=#3]
    ({#1+1},{#2-\rootthree}) circle[radius=#3]
    ({#1-1},{#2+\rootthree}) circle[radius=#3]
    ({#1+1},{#2+\rootthree}) circle[radius=#3]
  }
  \def\fundamentalcell{%
    (-1.5,{-\rootthree/2}) -- (0.5,{-\rootthree/2}) --
    (1.5,{\rootthree/2}) -- (-0.5,{\rootthree/2}) -- cycle
  }

  \pgfmathdeclarefunction{lowerDistance}{2}{%
    \pgfmathsetmacro{\uu}{mod(mod(#1,32)+32,32)}%
    \pgfmathsetmacro{\vv}{mod(mod(#2,32)+32,32)}%
    \pgfmathparse{4*min(
      \uu^2+\uu*\vv+\vv^2,
      (\uu-32)^2+(\uu-32)*\vv+\vv^2,
      \uu^2+\uu*(\vv-32)+(\vv-32)^2,
      (\uu-32)^2+(\uu-32)*(\vv-32)+(\vv-32)^2)}%
  }

  \begin{scope}
    \clip \fundamentalcell;
    \fill[black!14] (-2,-2) rectangle (2,2);
    \begin{scope}
      \clip \packingcircles{0}{0}{1};
      \clip \packingcircles{\cx}{\cy}{\innerRadius};
      \fill[white] (-2,-2) rectangle (2,2);
    \end{scope}

    \fill[even odd rule,figBlue,fill opacity=0.35]
      (-2,-2) rectangle (2,2) \packingcircles{0}{0}{1};
    \fill[even odd rule,figOrange,fill opacity=0.45]
      (-2,-2) rectangle (2,2) \packingcircles{\cx}{\cy}{1};
    \draw[figBlue!80!black,line width=0.65pt] \packingcircles{0}{0}{1};
    \draw[figOrange!80!black,line width=0.65pt] \packingcircles{\cx}{\cy}{1};
    \begin{scope}
      \clip \packingcircles{0}{0}{1};
      \draw[black!50,densely dashed,line width=0.4pt]
        \packingcircles{\cx}{\cy}{\innerRadius};
    \end{scope}

    \foreach \i in {-7,...,7} {
      \foreach \j in {-7,...,7} {
        \pgfmathtruncatemacro{\allowed}{
          lowerDistance(2*\i,2*\j)<1024 &&
          lowerDistance(2*\i-6,2*\j-2)<\supportThreshold}
        \ifnum\allowed=1
          \fill ({(2*\i+\j)/16},{\rootthree*\j/16}) circle[radius=0.65pt];
        \fi
      }
    }
  \end{scope}

  \draw[black!65,line width=0.6pt] \fundamentalcell;
  \foreach \x/\y in {0/0,\cx/\cy} {
    \draw[white,line width=2.4pt] ({\x-0.03},{\y-0.03}) -- ({\x+0.03},{\y+0.03})
      ({\x-0.03},{\y+0.03}) -- ({\x+0.03},{\y-0.03});
    \draw[black,line width=0.8pt] ({\x-0.03},{\y-0.03}) -- ({\x+0.03},{\y+0.03})
      ({\x-0.03},{\y+0.03}) -- ({\x+0.03},{\y-0.03});
  }
  \node[anchor=east,fill=white,inner sep=1pt] at (-0.06,0) {$\bm0$};
  \node[anchor=south,fill=white,inner sep=1pt] at (\cx,{\cy+0.06}) {$\bm t=\bm c$};
  \node[anchor=north] at (-0.5,{-\rootthree/2-0.05}) {$\bm e_1$};
  \node[anchor=east] at (-1.05,0) {$\bm e_2$};

  \begin{scope}[shift={(1.7,0.65)}]
    \filldraw[draw=figBlue!80!black,fill=figBlue!35] (0,-0.05) rectangle (0.16,0.05);
    \node[anchor=west] at (0.22,0) {$D$};
    \filldraw[draw=figOrange!80!black,fill=figOrange!45]
      (0,-0.33) rectangle (0.16,-0.23);
    \node[anchor=west] at (0.22,-0.28) {$D+\bm c$};
    \filldraw[draw=black!50,densely dashed,fill=black!14]
      (0,-0.61) rectangle (0.16,-0.51);
    \node[anchor=west] at (0.22,-0.56) {$\rho$-margin of $D+\bm c$};
    \fill (0.08,-0.84) circle[radius=0.65pt];
    \node[anchor=west] at (0.22,-0.84) {Admissible points (sample)};
  \end{scope}
\end{tikzpicture}
  \caption{The admissible region \eqref{eq:allowed-disjoint-weights} for $\bm c=(6\bm e_1+2\bm e_2)/32$,
    shown in a fundamental region of the torus (opposite sides identified).}
  \label{fig:disjoint-weight-support}
\end{figure}

\paragraph*{A weighted non-covering condition.}
Fix $\bm c\in\mathcal C_{12}$ and consider $\|\bm t-\bm c\|\le\rho$.
Set $M=512$ and place nonnegative weights $w_{ij}$ on the grid points $\bm x_{ij}=(i\bm e_1+j\bm e_2)/M\in\mathcal G_M$.
Choose the weights separately for each $\bm c$, subject to
\begin{equation}
  w_{ij}>0\ \Longrightarrow\quad
  d_T(\bm x_{ij},\bm0)<1,\qquad d_T(\bm x_{ij},\bm c)<1-\rho
  \label{eq:allowed-disjoint-weights}
\end{equation}
(Figure~\ref{fig:disjoint-weight-support}).
We call the set of points $\bm x\in T$ satisfying the two distance conditions in \eqref{eq:allowed-disjoint-weights} the \emph{admissible region},
and the points of $\mathcal G_M$ in it \emph{admissible points}.
The triangle inequality also gives $d_T(\bm x_{ij},\bm t)<1$,
so a point of positive weight belongs to neither $D$ nor $D+\bm t$.
Write $\mu_{\bm c}(E)=\sum_{\bm x_{ij}\in E}w_{ij}$ for the weight captured by $E\subseteq T$ and $W_{\bm c}=\mu_{\bm c}(T)$ for the total weight,
and let
\[
  H_{\bm c}(\bm t)=
    \max_{\substack{\bm s\in T\\
      d_T(\bm s,\bm0)\ge\delta,\ d_T(\bm s,\bm t)\ge\delta}}
    \mu_{\bm c}(D+\bm s)
\]
be the maximum weight captured by a remaining copy.
If the twelve copies cover $T$, the first two capture zero weight, so
\begin{equation}
  W_{\bm c}\le\sum_{\ell=3}^{12}\mu_{\bm c}(D+\bm p_\ell)
    \le10H_{\bm c}(\bm t)
  \label{eq:disjoint-weight-necessary}
\end{equation}
holds. Hence, if some weights satisfy $10H_{\bm c}(\bm t)<W_{\bm c}$ for every $\bm t$ in the neighborhood, the twelve copies cannot cover $T$.

\paragraph*{Bounding the weight using finitely many translations.}
Set $N=2048$ and $\eta=97/(84N)$.
As for $\rho$, we have $\eta>2/(\sqrt3N)$, so choosing a nearest grid point $\bm g_{\bm s}\in\mathcal G_N$ for each translation $\bm s\in T$ gives $d_T(\bm s,\bm g_{\bm s})<\eta$.
If $\bm x\in D+\bm s$, then $d_T(\bm x,\bm s)\ge1$, and hence $d_T(\bm x,\bm g_{\bm s})\ge1-\eta$.
If moreover $\bm s$ satisfies \eqref{eq:shortest-pair-conditions}, then, since $\delta=d_T(\bm t,\bm0)\ge d_T(\bm c,\bm0)-\rho$,
\begin{align*}
  d_T(\bm g_{\bm s},\bm0)&\ge\delta-\eta\ge d_T(\bm c,\bm0)-\rho-\eta,\\
  d_T(\bm g_{\bm s},\bm c)&\ge\delta-\rho-\eta\ge d_T(\bm c,\bm0)-2\rho-\eta,
\end{align*}
and thus $\bm g_{\bm s}$ lies in the candidate set
\begin{equation}
  \mathcal A_{\bm c}=\left\{\bm g\in\mathcal G_N:
    d_T(\bm g,\bm0)\ge d_T(\bm c,\bm0)-\rho-\eta,\
    d_T(\bm g,\bm c)\ge d_T(\bm c,\bm0)-2\rho-\eta\right\}.
  \label{eq:candidate-set}
\end{equation}
With the kernel $\kappa_D(\bm z)=\mathbf1\{d_T(\bm z,\bm0)\ge1-\eta\}$, where $\mathbf1\{\cdot\}$ denotes the indicator function, we obtain
\[
  \mu_{\bm c}(D+\bm s)\le\sum_{i,j}w_{ij}\kappa_D(\bm x_{ij}-\bm g_{\bm s}),
  \qquad
  H_{\bm c}(\bm t)\le
    \max_{\bm g\in\mathcal A_{\bm c}}\sum_{i,j}w_{ij}\kappa_D(\bm x_{ij}-\bm g)
    =:\overline H_{\bm c}.
\]
The right-hand side does not depend on $\bm t$, so verifying
\begin{equation}
  10\overline H_{\bm c}<W_{\bm c}
  \label{eq:disjoint-certificate-condition}
\end{equation}
rules out \eqref{eq:disjoint-weight-necessary} for every $\bm t$ in the neighborhood.
The 37 neighborhoods cover $\Omega_{12}$, and every center satisfies \eqref{eq:disjoint-certificate-condition}
(Section~\ref{sec:weights}). Thus \eqref{eq:uncovered-translations} holds, proving Theorem~\ref{thm:disjoint-lower}.

\paragraph*{The earlier numerical estimate.}
For the uncovered region $D$,
Aloupis--Hearn--Iwasawa--Uehara \cite[Lemma~3]{AloupisHearnIwasawaUehara2012CoveringPointsDisjointUnitDisks} use
\[
  \phi(x)=\frac{\sqrt3-\sqrt{1-x^2}-\sqrt{2|x|-x^2}}{\sqrt3}
  \qquad(-1\le x\le1),
\]
the fraction of a vertical line at horizontal position $x$ that lies in $D$, measured over one vertical period of length $2\sqrt3$.
The original paper describes the fundamental region as a regular hexagon; the formula does not give the fraction
of a vertical section of the hexagon, but the fraction over a full period, which is what the argument needs.
The function $\phi$ is even and 1-periodic.
For horizontal shifts $d_0=0,d_1,\ldots,d_{11}\in[0,1]$, if
$\min_{0\le x\le1}\sum_{j=0}^{11}\phi(x-d_j)<1$ always holds,
then some vertical line is not covered by the twelve translates, implying \eqref{eq:uncovered-translations}.
The original paper states that this minimum is maximized at $d_j=j/12$, with value approximately $0.942809<1$.
In fact,
\begin{equation}
  \min_{0\le x\le1}\sum_{j=0}^{11}\phi\!\left(x-\frac j{12}\right)
  =12-\frac2{\sqrt3}\sum_{j=0}^{11}\sqrt{1-\left(\frac{2j+1}{24}\right)^2}
  =1.088661\ldots>1.
  \label{eq:previous-bound-error}
\end{equation}
The minimum is attained at $x=1/24$: the sum has period $1/12$, is symmetric about $1/24$,
and is convex on $(0,1/12)$ because $\phi$ is convex on $(0,1)$ and no shifted argument crosses an integer there.
Equally spaced shifts do maximize the minimum: as a function of the circular distance in $[0,1/2]$,
$\phi$ is non-increasing and strictly convex, so the theorem of Hardin, Kendall, and Saff
\cite{HardinKendallSaff2013Polarization} applies.
With eleven equally spaced shifts, the minimum is
\[
  11-\frac2{\sqrt3}\sum_{j=0}^{10}\sqrt{1-\left(\frac{2j+1}{22}\right)^2}=0.994307\ldots<1,
\]
so the argument of \cite{AloupisHearnIwasawaUehara2012CoveringPointsDisjointUnitDisks}
establishes $\sigma\ge11$ but not $\sigma\ge12$.\footnote{%
One of the authors of \cite{AloupisHearnIwasawaUehara2012CoveringPointsDisjointUnitDisks}
confirmed the calculation error and that the argument yields only $\sigma\ge11$ (R.~Uehara, personal communication, 2026).}

\subsection{An Exact Cover of Eighteen Points by Unit Disks}
\label{sec:exact-lower}

\begin{theorem}
\label{thm:exact-lower}
Every set of eighteen points in the plane admits an exact cover by unit disks. In particular, $\widehat{\sigma}\ge18$.
\end{theorem}

For a lattice arrangement of disks to cover a point exactly once, the point must avoid both gaps and overlaps.
However, if a disk containing that point alone can be added later, the point may be left uncovered and need only avoid overlaps.
We reduce to the case of at least four such points, select four of them,
and use for them a smaller forbidden region than for the remaining fourteen points.

\paragraph*{Generalized boundary points.}
A point $\bm p$ of a finite set $X$ is a \emph{generalized boundary point}
if some unit disk contains $\bm p$ and no other point of $X$.
By Chun--Kipp--Roch \cite[Section~2, Generalized Extension Argument, (2)]{ChunKippRoch2025ExactCoveringUnitDisks},
every finite point set with at most three generalized boundary points that is not contained in a line admits an exact cover
(for collinear sets this is trivial \cite[Section~2]{ChunKippRoch2025ExactCoveringUnitDisks}).
It therefore suffices to consider eighteen-point sets with at least four generalized boundary points.

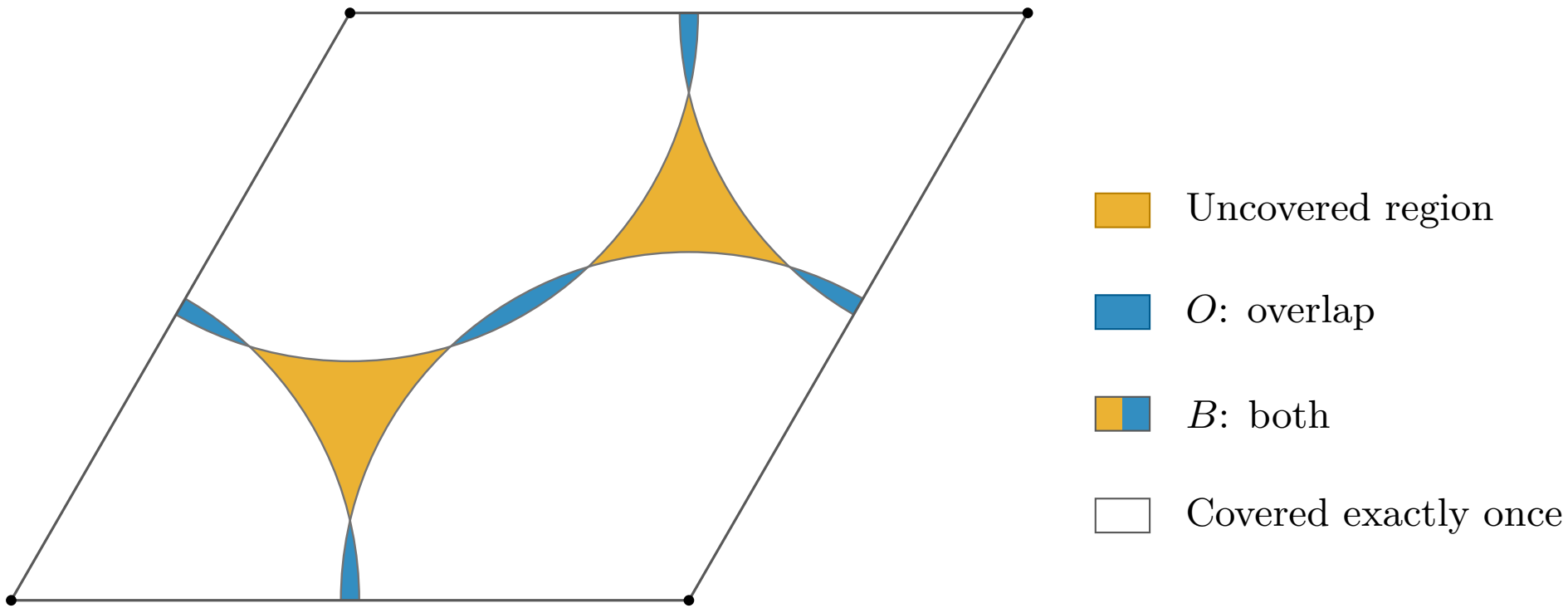
\begin{figure}[htbp]
  \centering
  \begin{tikzpicture}[x=2.7cm,y=2.7cm,font=\small]
  \pgfmathsetmacro{\rootthree}{sqrt(3)}
  \pgfmathsetmacro{\radius}{38/37}
  \def\centers{0/0,2/0,1/\rootthree,3/\rootthree}
  \def\fundamentalcell{%
    (0,0) -- (2,0) -- (3,\rootthree) -- (1,\rootthree) -- cycle
  }

  \begin{scope}
    \clip \fundamentalcell;
    \fill[figOrange!80] \fundamentalcell;
    \foreach \x/\y in \centers {
      \fill[white] (\x,\y) circle[radius=\radius];
    }
    \foreach \x/\y [count=\i] in \centers {
      \foreach \u/\v [count=\j] in \centers {
        \ifnum\j>\i
          \begin{scope}
            \clip (\x,\y) circle[radius=\radius];
            \fill[figBlue!80] (\u,\v) circle[radius=\radius];
          \end{scope}
        \fi
      }
    }
    \foreach \x/\y in \centers {
      \draw[black!55,line width=0.45pt] (\x,\y) circle[radius=\radius];
    }
  \end{scope}

  \draw[black!65,line width=0.6pt] \fundamentalcell;
  \foreach \x/\y in \centers {
    \fill (\x,\y) circle[radius=1.2pt];
  }

  \begin{scope}[shift={(3.2,1.15)}]
    \filldraw[draw=figOrange!80!black,fill=figOrange!80]
      (0,-0.05) rectangle (0.16,0.05);
    \node[anchor=west] at (0.22,0) {Uncovered region};
    \filldraw[draw=figBlue!80!black,fill=figBlue!80]
      (0,-0.35) rectangle (0.16,-0.25);
    \node[anchor=west] at (0.22,-0.30) {$O$: overlap};
    \fill[figOrange!80] (0,-0.65) rectangle (0.08,-0.55);
    \fill[figBlue!80] (0.08,-0.65) rectangle (0.16,-0.55);
    \draw[black!65,line width=0.4pt] (0,-0.65) rectangle (0.16,-0.55);
    \node[anchor=west] at (0.22,-0.60) {$B$: both};
    \draw[black!65,line width=0.4pt] (0,-0.95) rectangle (0.16,-0.85);
    \node[anchor=west] at (0.22,-0.90) {Covered exactly once};
  \end{scope}
\end{tikzpicture}
  \caption{A fundamental region of the lattice arrangement with disks of radius $r=38/37$; black dots are disk centers.}
  \label{fig:exact-forbidden-regions}
\end{figure}

\paragraph*{Two types of forbidden regions.}
Increase the radius of the disks centered at the points of $\Lambda$ to $r=38/37$.
Since $r>1$, adjacent disks overlap, and since $r<2/\sqrt3$, the centers of the lattice triangles stay uncovered, so gaps remain.
Let $d_1(\bm x)\le d_2(\bm x)$ be the two smallest distances from $\bm x$ to lattice points, counted with multiplicity;
both are $\Lambda$-periodic and $\mathfrak G$-invariant, and $d_1(\bm x)=d_T(\bm x,\bm0)$.
Define
\begin{equation}
  B=\{\bm x:d_1(\bm x)\ge r\}\cup\{\bm x:d_2(\bm x)\le r\},
  \qquad
  O=\{\bm x:d_2(\bm x)\le r\}
  \label{eq:exact-forbidden-regions}
\end{equation}
(Figure~\ref{fig:exact-forbidden-regions}).
A point outside $B$ is covered by exactly one disk, and a point outside $O$ by at most one;
we use $B$ as the forbidden region for points to be covered exactly once and $O$ for points to be covered at most once.
The boundary case $d_2=r$ is included in $B$ and $O$; this only enlarges the forbidden regions.
Both sets are centrally symmetric and $\mathfrak G$-invariant.
The radius $38/37$ is a simple rational number close to $1/\cos(7\pi/96)=1.0268\ldots$,
which minimizes the area sum $14\operatorname{area}(B)+4\operatorname{area}(O)$.

\paragraph*{Reduction.}
Let $X$ be an eighteen-point set, select four of its generalized boundary points, and scale by $r$ to obtain
$Y=rX=\{\bm y_1,\ldots,\bm y_{18}\}$, listing the four selected points last.
By central symmetry of $B$ and $O$, the set of translations $\bm u$ for which $\bm y_i$ is not covered exactly once
by the disks of radius $r$ centered at $\Lambda+\bm u$ is contained in $B+\bm y_i$,
and the set of translations for which $\bm y_i$ is covered more than once is contained in $O+\bm y_i$.
We call $\bm y_1,\ldots,\bm y_{14}$ and their copies $B+\bm y_i$ of type $B$, and $\bm y_{15},\ldots,\bm y_{18}$ and $O+\bm y_i$ of type $O$.
Hence, if
\begin{equation}
  T\ne\bigcup_{i=1}^{14}(B+\bm y_i)\ \cup\ \bigcup_{i=15}^{18}(O+\bm y_i),
  \label{eq:exact-mixed-noncovering}
\end{equation}
some translate of the lattice arrangement covers $\bm y_1,\ldots,\bm y_{14}$ exactly once and
$\bm y_{15},\ldots,\bm y_{18}$ at most once.
For each of the four selected points, some disk of radius $r$ contains it and no other point of $Y$;
adding such a disk for each uncovered one,
discarding the disks that contain no point of $Y$ and scaling by $1/r$ gives an exact cover of $X$.
This is the argument in the proof of \cite[Lemma~2.14]{ChunKippRoch2025ExactCoveringUnitDisks} with their parameter $k$ equal to $4$;
our $B$ and $O$ are the closures of their $R_0\cup R_2$ and $R_2$,
and we replace their area estimate by the weighted estimate below.

\paragraph*{Normalizing a closest pair of type $B$ and reduction to 109 neighborhoods.}
Choose a closest pair, with respect to $d_T$, among the fourteen points of type $B$ and denote its distance by $\delta$.
The packing-density argument of Section~\ref{sec:disjoint-lower} gives $14\pi(\delta/2)^2\le\pi$, that is, $\delta\le2/\sqrt{14}$.
Since both $B$ and $O$ are $\mathfrak G$-invariant, translating all eighteen points or applying an element of $\mathfrak G$
does not change whether \eqref{eq:exact-mixed-noncovering} holds.
We may therefore relabel the points of type $B$ and take the closest pair to be $\bm y_1=\bm0,\bm y_2=\bm t$,
where $\|\bm t\|=d_T(\bm t,\bm0)=\delta$ and
\[
  \bm t\in\Omega_{14}:=\left\{(x,y)\in\mathbb R^2:\|(x,y)\|\le\frac2{\sqrt{14}},\ 0\le\sqrt3\,y\le x\right\}.
\]
The translation vector $\bm s$ of each of the remaining twelve copies of type $B$ satisfies \eqref{eq:shortest-pair-conditions} with the present $\delta$ and $\bm t$.
The four translations of type $O$ are not restricted in this way.

Set $L=64$ and $\rho=97/(84L)$, and use the center set
\begin{equation}
  \mathcal C_{14}=\left\{\frac{i\bm e_1+j\bm e_2}{L}:
    i,j\in\mathbb Z,\ 0\le j\le i,\ 14(i^2+ij+j^2)\le\bigl(L+\sqrt{14/3}\bigr)^2\right\}.
  \label{eq:exact-covering-centers}
\end{equation}
This set has 109 points, and their $\rho$-neighborhoods cover $\Omega_{14}$.
Indeed, the reflection argument of Section~\ref{sec:disjoint-lower} allows us to choose a point
$\bm c=(i\bm e_1+j\bm e_2)/L$ of $\Lambda/L$ nearest to $\bm t$ with $0\le j\le i$.
Then $\|\bm t-\bm c\|\le2/(\sqrt3L)<\rho$ and $\|\bm c\|\le2/\sqrt{14}+2/(\sqrt3L)$,
which in lattice coordinates is the quadratic inequality in \eqref{eq:exact-covering-centers}.

\paragraph*{A weighted non-covering condition.}
Fix $\bm c\in\mathcal C_{14}$ and consider $\|\bm t-\bm c\|\le\rho$.
Set $M=512$ and place nonnegative weights $w_{ij}$ on the points $\bm x_{ij}=(i\bm e_1+j\bm e_2)/M$ of $\mathcal G_M$, subject to
\begin{equation}
  w_{ij}>0\ \Longrightarrow\quad
  d_1(\bm x_{ij})<r<d_2(\bm x_{ij}),\qquad
  d_1(\bm x_{ij}-\bm c)<r-\rho,\qquad
  d_2(\bm x_{ij}-\bm c)>r+\rho.
  \label{eq:exact-allowed-weights}
\end{equation}
In this section, the admissible region is the set of points $\bm x\in T$ satisfying the three distance conditions in \eqref{eq:exact-allowed-weights},
and the admissible points are the points of $\mathcal G_M$ in it.
Both $d_1$ and $d_2$ are 1-Lipschitz with respect to $d_T$.
Indeed, the $\ell$ lattice points nearest to $\bm x$ lie within distance $d_\ell(\bm x)+\|\bm x-\bm y\|$ of $\bm y$;
exchanging $\bm x,\bm y$ and using periodicity gives $|d_\ell(\bm x)-d_\ell(\bm y)|\le d_T(\bm x,\bm y)$.
Thus every point of positive weight satisfies $d_1(\bm x_{ij}-\bm t)<r<d_2(\bm x_{ij}-\bm t)$
and belongs to neither $B$ nor $B+\bm t$.
As in Section~\ref{sec:disjoint-lower}, write $\mu_{\bm c}$ for the weight captured by a set and $W_{\bm c}$ for the total weight.
Then $\mu_{\bm c}(B)=\mu_{\bm c}(B+\bm t)=0$, so if the eighteen copies cover $T$,
\begin{equation}
  W_{\bm c}\le
    \sum_{i=3}^{14}\mu_{\bm c}(B+\bm y_i)+
    \sum_{i=15}^{18}\mu_{\bm c}(O+\bm y_i)
  \label{eq:exact-weight-necessary}
\end{equation}
holds.

\paragraph*{Bounding the weights of the two types of copies using finitely many translations.}
Set $N=4096$ and $\eta=97/(84N)$, and choose a nearest grid point $\bm g_{\bm s}\in\mathcal G_N$ for each translation $\bm s\in T$.
Define the kernels
\[
  \kappa_B(\bm z)=\mathbf1\{d_1(\bm z)\ge r-\eta\ \text{or}\ d_2(\bm z)\le r+\eta\},\qquad
  \kappa_O(\bm z)=\mathbf1\{d_2(\bm z)\le r+\eta\}.
\]
Since $d_T(\bm s,\bm g_{\bm s})<\eta$, the Lipschitz bounds imply that
$\kappa_B(\bm x-\bm g_{\bm s})=1$ whenever $\bm x\in B+\bm s$, and $\kappa_O(\bm x-\bm g_{\bm s})=1$ whenever $\bm x\in O+\bm s$.
Let $\mathcal A_{\bm c}$ be the set in \eqref{eq:candidate-set} with the present values of $\rho,\eta,N$.
For type $B$, \eqref{eq:shortest-pair-conditions} and $\delta\ge d_T(\bm c,\bm0)-\rho$ give
$\bm g_{\bm s}\in\mathcal A_{\bm c}$ by the same two triangle inequalities as in Section~\ref{sec:disjoint-lower}.
For type $O$, we use all of $\mathcal G_N$. Setting
\[
  \overline H^B_{\bm c}=\max_{\bm g\in\mathcal A_{\bm c}}\sum_{i,j}w_{ij}\kappa_B(\bm x_{ij}-\bm g),\qquad
  \overline H^O_{\bm c}=\max_{\bm g\in\mathcal G_N}\sum_{i,j}w_{ij}\kappa_O(\bm x_{ij}-\bm g),
\]
we bound the weight captured by each of the remaining twelve copies of type $B$ by $\overline H^B_{\bm c}$
and that captured by each of the four copies of type $O$ by $\overline H^O_{\bm c}$.
Thus
\begin{equation}
  12\overline H^B_{\bm c}+4\overline H^O_{\bm c}<W_{\bm c}
  \label{eq:exact-certificate-condition}
\end{equation}
rules out \eqref{eq:exact-weight-necessary} for every $\bm t$ in the neighborhood.
The 109 neighborhoods cover $\Omega_{14}$, and every center satisfies \eqref{eq:exact-certificate-condition}
(Section~\ref{sec:weights}). Thus \eqref{eq:exact-mixed-noncovering} holds, proving Theorem~\ref{thm:exact-lower}.

\subsection{Searching for and Verifying Weights}
\label{sec:weights}

The weights for each center are found by linear programming;
the verifier in the supplementary material rounds them to integers and confirms \eqref{eq:disjoint-certificate-condition} and \eqref{eq:exact-certificate-condition} in integer arithmetic.

\paragraph*{Certificates.}
To reduce the number of variables of the linear program, the index range of $\mathcal G_M$ is divided into $K$ parts in each direction,
giving $K\times K$ blocks ($K=24$ for twelve points and $K=32$ for eighteen points), and the admissible points of a block share a common weight.
Writing $(a,b)=(\lfloor Ki/M\rfloor,\lfloor Kj/M\rfloor)$ for the block of $\bm x_{ij}$,
a certificate consists of nonnegative integer block weights $b_{ab}$ together with the parameters $L,M,N,K$ and $\bm c$;
it sets $w_{ij}=b_{ab}$ for the admissible points of block $(a,b)$ and $w_{ij}=0$ elsewhere.
From the certificate alone, the verifier constructs the admissible points, kernels, and candidate sets with exact integer predicates,
computes the weights captured by the candidates by integer convolution,
and checks \eqref{eq:disjoint-certificate-condition} or \eqref{eq:exact-certificate-condition} directly.

\paragraph*{Exact verification.}
The squared distance of a point $(i\bm e_1+j\bm e_2)/\nu$ in lattice coordinates from the origin is $4(i^2+ij+j^2)/\nu^2$,
and the torus distance is a minimum over finitely many lattice translates,
so comparisons with rational radii, and the predicates of the candidate set \eqref{eq:candidate-set},
which compare a distance with a distance minus a rational, are decided exactly in integers.
Since $N$ is a multiple of $M$, the weights embed in an $N\times N$ array $f$: with $h=N/M$, set $f_{hi,hj}=w_{ij}$ and all other entries to zero.
For $\bm g_{uv}=(u\bm e_1+v\bm e_2)/N$, the weight $\sum_{i,j}w_{ij}\kappa(\bm x_{ij}-\bm g_{uv})$ captured at $\bm g_{uv}$ with respect to a kernel $\kappa\in\{\kappa_D,\kappa_B,\kappa_O\}$
equals, with $\kappa_{ij}=\kappa(\bm g_{ij})$, the circular convolution
\begin{equation}
  V_{uv}=\sum_{i,j=0}^{N-1}f_{ij}\kappa_{(u-i)\bmod N,\,(v-j)\bmod N},
  \label{eq:disjoint-periodic-convolution}
\end{equation}
since $\kappa$ is even.
We compute it exactly, by Kronecker substitution \cite[Section~2]{Harvey2009KroneckerSubstitution},
as the product of two integer polynomials in arbitrary-precision integer arithmetic.

\begin{figure}[htbp]
  \centering
  \input{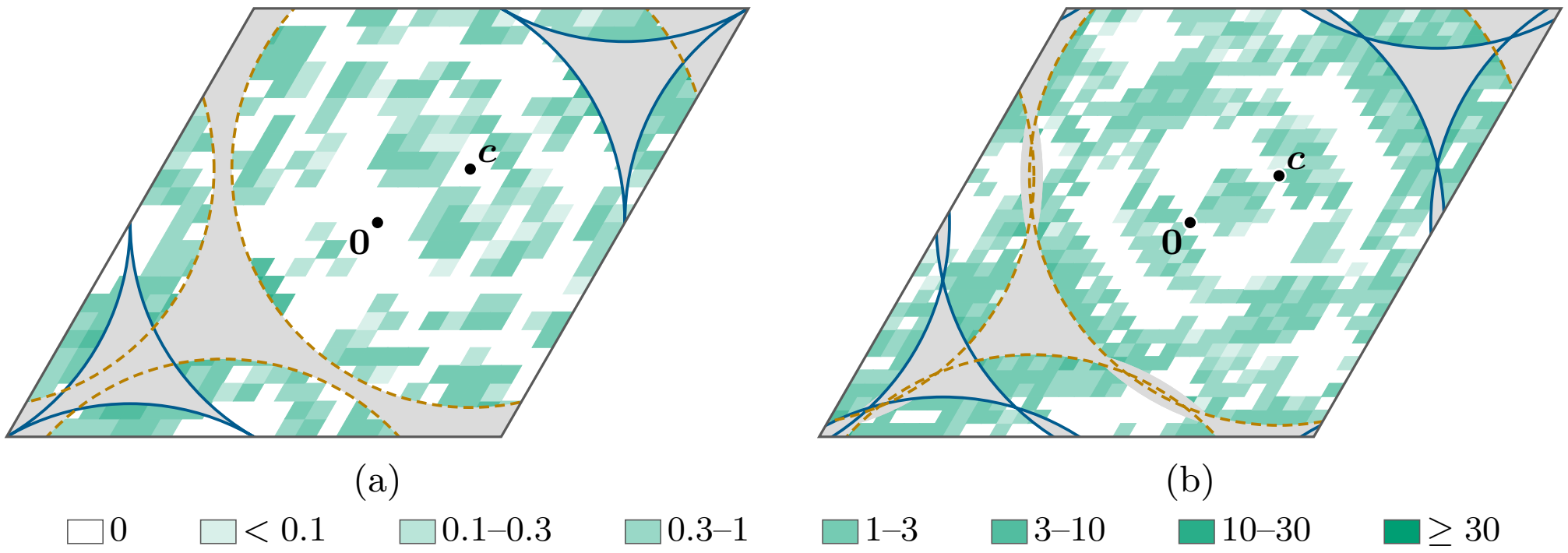}
\begin{tikzpicture}[font=\small]
  \pgfmathsetmacro{\rootthree}{sqrt(3)}
  \def\fundamentalcell{%
    (-1.5,{-\rootthree/2}) -- (0.5,{-\rootthree/2}) --
    (1.5,{\rootthree/2}) -- (-0.5,{\rootthree/2}) -- cycle
  }
  \def\latticecircles#1#2#3{%
    \foreach \m in {-2,...,2} {
      \foreach \n in {-1,0,1} {
        ({#1+2*\m+\n},{#2+\rootthree*\n}) circle[radius=#3]
      }
    }
  }
  \def\latticeoverlaps#1#2#3{%
    \foreach \m in {-2,...,2} {
      \foreach \n in {-1,0,1} {
        \foreach \mm in {-2,...,2} {
          \foreach \nn in {-1,0,1} {
            \pgfmathtruncatemacro{\adjacent}{(2*\m+\n-2*\mm-\nn)^2+3*(\n-\nn)^2==4}
            \ifnum\adjacent=1
              \begin{scope}
                \clip ({#1+2*\m+\n},{#2+\rootthree*\n}) circle[radius=#3];
                \fill[black!14] ({#1+2*\mm+\nn},{#2+\rootthree*\nn}) circle[radius=#3];
              \end{scope}
            \fi
          }
        }
      }
    }
  }

  \begin{scope}[x=2.1cm,y=2.1cm]
    \pgfmathsetmacro{\cx}{12/32}
    \pgfmathsetmacro{\cy}{4*sqrt(3)/32}
    \pgfmathsetmacro{\inner}{1-97/(84*32)}
    \begin{scope}
      \clip \fundamentalcell;
      \fill[black!14] (-2,-2) rectangle (2,2);
      \begin{scope}
        \clip \latticecircles{0}{0}{1};
        \clip \latticecircles{\cx}{\cy}{\inner};
        \fill[white] (-2,-2) rectangle (2,2);
        \begin{scope}[x={(4.2cm,0cm)},y={(2.1cm,3.6373cm)}]
          \foreach \u/\v/\p in \certificateDisjointBlocks {
            \fill[figGreen!\p,draw=figGreen!\p,line width=0.1pt]
              (\u,\v) -- ++({1/\certificateDisjointK},0) -- ++(0,{1/\certificateDisjointK}) -- ++({-1/\certificateDisjointK},0) -- cycle;
          }
        \end{scope}
      \end{scope}
      \draw[figBlue!80!black,line width=0.7pt] \latticecircles{0}{0}{1};
      \draw[figOrange!80!black,dash pattern=on 2.4pt off 1.4pt,line width=0.7pt] \latticecircles{\cx}{\cy}{\inner};
    \end{scope}
    \draw[black!65,line width=0.6pt] \fundamentalcell;
    \foreach \x/\y/\lab/\anc in {0/0/$\bm0$/north east,\cx/\cy/$\bm c$/south west} {
      \filldraw[fill=black,draw=white,line width=0.5pt] (\x,\y) circle[radius=1.6pt];
      \node[anchor=\anc,inner sep=1.5pt] at (\x,\y) {\lab};
    }
    \node[anchor=north] at (0,{-\rootthree/2-0.05}) {(a)};
  \end{scope}

  \begin{scope}[xshift=6.9cm,x=2.1cm,y=2.1cm]
    \pgfmathsetmacro{\cx}{23/64}
    \pgfmathsetmacro{\cy}{7*sqrt(3)/64}
    \pgfmathsetmacro{\rr}{38/37}
    \pgfmathsetmacro{\rho}{97/(84*64)}
    \begin{scope}
      \clip \fundamentalcell;
      \fill[black!14] (-2,-2) rectangle (2,2);
      \begin{scope}
        \clip \latticecircles{0}{0}{\rr};
        \clip \latticecircles{\cx}{\cy}{\rr-\rho};
        \fill[white] (-2,-2) rectangle (2,2);
        \begin{scope}[x={(4.2cm,0cm)},y={(2.1cm,3.6373cm)}]
          \foreach \u/\v/\p in \certificateExactBlocks {
            \fill[figGreen!\p,draw=figGreen!\p,line width=0.1pt]
              (\u,\v) -- ++({1/\certificateExactK},0) -- ++(0,{1/\certificateExactK}) -- ++({-1/\certificateExactK},0) -- cycle;
          }
        \end{scope}
      \end{scope}
      \latticeoverlaps{0}{0}{\rr}
      \latticeoverlaps{\cx}{\cy}{\rr+\rho}
      \draw[figBlue!80!black,line width=0.7pt] \latticecircles{0}{0}{\rr};
      \draw[figOrange!80!black,dash pattern=on 2.4pt off 1.4pt,line width=0.7pt] \latticecircles{\cx}{\cy}{\rr-\rho};
    \end{scope}
    \draw[black!65,line width=0.6pt] \fundamentalcell;
    \foreach \x/\y/\lab/\anc in {0/0/$\bm0$/north east,\cx/\cy/$\bm c$/south west} {
      \filldraw[fill=black,draw=white,line width=0.5pt] (\x,\y) circle[radius=1.6pt];
      \node[anchor=\anc,inner sep=1.5pt] at (\x,\y) {\lab};
    }
    \node[anchor=north] at (0,{-\rootthree/2-0.05}) {(b)};
  \end{scope}

  \def\legendswatch#1{\tikz[baseline=-0.6ex]\filldraw[fill=figGreen!#1,draw=black!65,line width=0.3pt]
    (0,-0.1) rectangle (0.3,0.1);}
  \node[anchor=north,font=\footnotesize,inner sep=0pt] at (3.45cm,-2.5cm) {%
    \legendswatch{0}\,$0$\qquad
    \legendswatch{15}\,$<0.1$\qquad
    \legendswatch{27}\,$0.1$--$0.3$\qquad
    \legendswatch{40}\,$0.3$--$1$\qquad
    \legendswatch{54}\,$1$--$3$\qquad
    \legendswatch{68}\,$3$--$10$\qquad
    \legendswatch{84}\,$10$--$30$\qquad
    \legendswatch{100}\,$\ge30$};
\end{tikzpicture}
  \caption{The certificate weights for the two tightest centers:
    (a) $\bm c=(4\bm e_1+4\bm e_2)/32$ for twelve points ($K=24$), (b) $\bm c=(8\bm e_1+7\bm e_2)/64$ for eighteen points ($K=32$),
    in the fundamental region of Figure~\ref{fig:disjoint-weight-support}.
    Gray: outside the admissible region; white: the part of the admissible region with block weight zero;
    green: the part with positive block weight, in classes by the ratio of the block weight to the median
    positive block weight within the panel (legend).
    Solid blue: $d_T(\bm x,\bm0)=1$ in (a) and the circles of radius $r$ about the points of $\Lambda$ in (b);
    dashed orange: $d_T(\bm x,\bm c)=1-\rho$ in (a) and the circles of radius $r-\rho$ about the points of $\bm c+\Lambda$ in (b).}
  \label{fig:certificate-weights}
\end{figure}

\paragraph*{Results.}
For twelve points, all 37 centers satisfy \eqref{eq:disjoint-certificate-condition},
and for eighteen points, all 109 centers satisfy \eqref{eq:exact-certificate-condition}.
The largest values of $10\overline H_{\bm c}/W_{\bm c}$ and of
$(12\overline H^B_{\bm c}+4\overline H^O_{\bm c})/W_{\bm c}$ are $0.999630\ldots$ and $0.999639\ldots$, respectively.
Figure~\ref{fig:certificate-weights} shows the weights for the two centers attaining these maxima.

\paragraph*{Search.}
The linear program has one real weight $\omega_{ab}\ge0$ per block $(a,b)$, shared by its admissible points.
We normalize the total weight $W_{\bm c}$ to one.
For twelve points, we minimize $10\beta$ subject to every candidate $\bm g\in\mathcal A_{\bm c}$ capturing weight at most $\beta$ with respect to $\kappa_D$.
For eighteen points, we minimize $12\beta+4\beta'$ subject to every $\bm g\in\mathcal A_{\bm c}$ capturing weight at most $\beta$ with respect to $\kappa_B$
and every $\bm g\in\mathcal G_N$ capturing weight at most $\beta'$ with respect to $\kappa_O$.
An objective value below one gives \eqref{eq:disjoint-certificate-condition} or \eqref{eq:exact-certificate-condition} before rounding.
The linear program is solved by constraint generation, as in art gallery algorithms
\cite[Algorithm~1]{KrollerEtAl2012ArtGallery}:
starting from a subset of the constraints, we repeatedly solve the program,
evaluate all constraints by \eqref{eq:disjoint-periodic-convolution} with the FFT, and add the most violated ones,
until the objective evaluated on all constraints is below $1-2^{-12}$.
The verifier multiplies each $\omega_{ab}$ by $2^{32}$ and rounds it to the integer $b_{ab}$.
The solver and the parameters of the constraint generation are recorded in the supplementary material.
Neither suboptimality of the solution found nor floating-point error in this search affects the conclusion.

\section{Conclusion}
\label{sec:conclusion}

We have proved $12\le\sigma\le42$ and $18\le\widehat{\sigma}\le137$, each by a rigorous finite computation;
for $\sigma\ge12$, we identified the numerical error in the previous proof outline and gave a proof independent of it.
Substantial gaps remain between the bounds, and the exact values of $\sigma$ and $\widehat{\sigma}$ are open.
For the upper bounds, one direction is to construct smaller finite counterexamples guided by local configurations.
For the lower bounds, the estimate of Section~\ref{sec:disjoint-lower} cannot reach thirteen points, whatever the weights:
when the closest pair nearly coincides, a remaining copy captures on average a fraction of the total weight close to $1-\pi/(2\sqrt3)=0.0931\ldots>1/11$,
the area of $D$ relative to $T$.
With each remaining copy bounded separately, going beyond twelve points therefore requires fixing more than two of the points.
Even then, translates of $S$ in a fixed orientation cannot guarantee more than seventeen points:
there is a set of eighteen points contained in no translate of $S$ (Appendix~\ref{app:translation-limit}).
The arrangement of Section~\ref{sec:exact-lower} is subject to a limit of the same kind.
Going further requires enlarging the family of disk arrangements used, for example by allowing rotations or arrangements other than the densest packing,
as already suggested in \cite{AloupisHearnIwasawaUehara2012CoveringPointsDisjointUnitDisks}.

\bibliography{references}

\section*{AI Statement}

\subparagraph*{Lower bounds.}
The idea of replacing area by weights adapted to the points is ours.
We turned it into complete proofs (reducing to finitely many neighborhoods and formulating the weight search)
in dialogue with OpenAI's GPT-6 Pro, which also drafted them.

\subparagraph*{Upper bounds.}
We found the 43-point and 138-point configurations.
We used OpenAI's GPT-5.5 in Codex to run many experiments on candidate configurations.

\subparagraph*{Contact thresholds (Appendix~\ref{app:contact-threshold}).}
The proof of the theorem on contact configurations was found in dialogue with, and drafted by,
Anthropic's Claude (Opus 5.5, Fable 5.1, Fable 5.2) and OpenAI's GPT-6 Astra in Codex.
We posed the questions, checked the answers and requested corrections.

\subparagraph*{Cell-split threshold (Appendix~\ref{app:cell-split}).}
The proof that a cell can be split at every spacing above the threshold was found in dialogue with, and drafted by,
OpenAI's GPT-6 Pro and GPT-6.2 Astra and Anthropic's Claude Fable 5.2.

\subparagraph*{Translation limit (Appendix~\ref{app:translation-limit}).}
The 18-point configuration and its proof were found by Anthropic's Claude Fable 5.1, at our request.

\subparagraph*{Code.}
The verification programs were drafted by the models above and rewritten by one of us;
most of their tests were written by the models.

\medskip\noindent
One of us checked all proofs in full.

\clearpage
\appendix

\section{Contact Configurations and Thresholds}
\label{app:contact-threshold}

\subsection{A Theorem on Contact Configurations}
\label{app:contact-theorem}

In this appendix we write $B(\bm c)$ for the open unit disk $B(\bm c,1)$ centered at $\bm c$,
and we set $\lambda X=\{\lambda\bm x:\bm x\in X\}$ for a point set $X$ and $\lambda>0$.

\begin{theorem}
\label{thm:contact-threshold}
Let $\bm c_1,\bm c_2,\bm c_3$ be three points at pairwise distance $2$, and for $j=1,2,3$
let $G_j$ be a nonempty finite set of points on the boundary circle of $B(\bm c_j)$.
Suppose that there is a point $\bm q$ with the following properties.
\begin{enumerate}
  \item[(i)] $\bm q$ lies in the interior of the triangle $\bm c_1\bm c_2\bm c_3$.
  \item[(ii)] For each $j$, the segment $\bm c_j\bm q$ meets the convex hull $\operatorname{conv}G_j$ of $G_j$.
  \item[(iii)] For each $j$ and each $\bm p\in G_j$, the ray from $\bm q$ through $\bm p$ enters $B(\bm c_j)$ at $\bm p$
    (that is, $\langle\bm p-\bm q,\bm c_j-\bm p\rangle>0$).
\end{enumerate}
Then, for $0<\lambda\le1$, there are no three pairwise disjoint open unit disks that contain
$\lambda G_1$, $\lambda G_2$, and $\lambda G_3$, respectively.
On the other hand, for some $\lambda_0>1$, such disks exist whenever $1<\lambda<\lambda_0$.
\end{theorem}

\begin{proof}
Changing the center of scaling does not affect whether such disks exist, so we may take $\bm q$ to be the origin.
We keep the disks $B(\bm c_j)$ fixed and scale only the points of $G_j$ by $\lambda$.

We first prove the second statement. By (iii), for each $\bm p\in G_j$ the ray from the origin through $\bm p$
lies inside $B(\bm c_j)$ just beyond $\bm p$.
Since there are only finitely many points, each $\lambda G_j$ is contained in $B(\bm c_j)$ when $\lambda>1$ is sufficiently close to $1$.
The disks $B(\bm c_j)$ are pairwise disjoint, which proves the second statement.

We now prove the first statement. Let $0<\lambda\le1$ and suppose that pairwise disjoint open unit disks $B(\bm y_j)$
contain $\lambda G_j$.
By (iii), the ray from the origin through $\bm p\in G_j$ stays outside $B(\bm c_j)$ until it reaches $\bm p$.
Hence $\|\lambda\bm p-\bm y_j\|<1\le\|\lambda\bm p-\bm c_j\|$ for every $\bm p\in G_j$.
The set $\{\bm z:\|\bm z-\bm y_j\|<\|\bm z-\bm c_j\|\}$ is an open half-plane,
so it contains $\operatorname{conv}(\lambda G_j)$.
Take a point $\bm g_j$ of the intersection in (ii); then
$\lambda\bm g_j\in\operatorname{conv}(\lambda G_j)$, and $\lambda\bm g_j$ also lies on the segment $\bm c_j\bm 0$ because $\lambda\le1$.
Thus the half-plane contains the point $\lambda\bm g_j$ of the segment $\bm c_j\bm 0$ but not its endpoint $\bm c_j$, and therefore contains the other endpoint $\bm 0$.
That is, $\|\bm y_j\|<\|\bm c_j\|$ for each $j$.

By (i), there are weights $m_j>0$ with $\sum_jm_j\bm c_j=\bm 0$.
Since the disks $B(\bm y_j)$ are pairwise disjoint, $\|\bm y_j-\bm y_l\|\ge2=\|\bm c_j-\bm c_l\|$ for $j\ne l$.
Together with $\|\bm y_j\|<\|\bm c_j\|$, this gives, for all $j$ and $l$ (including $j=l$),
\[
  2\langle\bm y_j,\bm y_l\rangle
  =\|\bm y_j\|^2+\|\bm y_l\|^2-\|\bm y_j-\bm y_l\|^2
  <\|\bm c_j\|^2+\|\bm c_l\|^2-\|\bm c_j-\bm c_l\|^2
  =2\langle\bm c_j,\bm c_l\rangle.
\]
Multiplying by $m_jm_l$ and summing over all pairs $(j,l)$, we obtain
\[
  0\le\Bigl\|\sum_jm_j\bm y_j\Bigr\|^2
  =\sum_{j,l}m_jm_l\langle\bm y_j,\bm y_l\rangle
  <\sum_{j,l}m_jm_l\langle\bm c_j,\bm c_l\rangle
  =\Bigl\|\sum_jm_j\bm c_j\Bigr\|^2=0,
\]
a contradiction.
\end{proof}

The last paragraph of the proof is the computation in Schoenberg's proof~\cite{Schoenberg1953KirzbraunValentine}
of Kirszbraun's theorem.
When each $G_j$ consists of one point and $\bm q$ is the centroid of the triangle $\bm c_1\bm c_2\bm c_3$,
the first statement for $\lambda=1$ is \cite[Lemma~4]{AloupisHearnIwasawaUehara2012CoveringPointsDisjointUnitDisks},
which goes back to \cite[Lemma~3]{OkayamaKiyomiUehara2011CoveringPointConfiguration}.

\subsection{Thresholds for the Square and the Parallelogram}
\label{app:square-threshold}
\label{app:parallelogram-threshold}

\begin{figure}[htbp]
  \centering
  \begin{tikzpicture}[font=\small]
  \pgfmathsetmacro{\side}{0.253141857057387}
  \pgfmathsetmacro{\halfside}{\side/2}
  \pgfmathsetmacro{\bottom}{sqrt(\side-\side*\side/4)}
  \pgfmathsetmacro{\rootthree}{sqrt(3)}
  \pgfmathsetmacro{\qy}{\bottom/(1-\side/2)}
  \pgfmathsetmacro{\pside}{0.2526218617789674}
  \def\squarecenters{-1/0/figOrange,1/0/figGreen,0/\rootthree/figBlue}
  \def\paracenters{-0.7733965550838346/0.6339225256957329/figOrange,
    -0.0610424397653615/-1.2349144426856279/figGreen,
    1.2012407927251562/0.3164208018612398/figBlue}

  \begin{scope}
    \node at (-2.7,0) {(a)};
    \begin{scope}[scale=0.9,shift={(0,-0.57735)}]
      \foreach \x/\y/\col in \squarecenters {
        \filldraw[fill=\col!25,draw=\col!80!black] (\x,\y) circle[radius=1];
      }
      \draw[thin,densely dashed,black!70] (-1,0) -- (1,0) -- (0,\rootthree) -- cycle;
      \foreach \x/\y/\col in \squarecenters {
        \draw[line width=0.5pt] (\x,\y) -- (0,\qy);
        \fill (\x,\y) circle[radius=1pt];
      }
      \draw[line width=0.5pt] (-\halfside,\bottom) rectangle (\halfside,\bottom+\side);
      \node[below left,inner sep=2pt] at (-1,0) {$\bm c_1$};
      \node[below right,inner sep=2pt] at (1,0) {$\bm c_2$};
      \node[above,inner sep=2.5pt] at (0,\rootthree) {$\bm c_3$};
    \end{scope}
    \draw[-latex,black!60,line width=0.5pt] (2.25,0) -- (3.35,0);
    \begin{scope}[xshift=6.3cm,scale=6.2,shift={(0,-0.6135)}]
      \begin{scope}
        \clip (-0.40,0.3235) rectangle (0.40,0.9035);
        \foreach \x/\y/\col in \squarecenters {
          \filldraw[fill=\col!25,draw=\col!80!black] (\x,\y) circle[radius=1];
        }
        \foreach \x/\y/\col in \squarecenters {
          \draw[line width=0.5pt] (\x,\y) -- (0,\qy);
        }
        \foreach \sgn in {-1,1} {
          \draw[densely dashed,line width=0.5pt] (0,\qy) -- ({\sgn*\halfside*1.45},{\qy+1.45*(\bottom+\side-\qy)});
        }
      \end{scope}
      \draw[semithick] (-\halfside,\bottom) rectangle (\halfside,\bottom+\side);
      \foreach \x in {-\halfside,\halfside} {
        \fill (\x,\bottom) circle[radius=0.35pt];
        \fill (\x,\bottom+\side) circle[radius=0.35pt];
      }
      \fill (0,\qy) circle[radius=0.35pt];
      \node[below,inner sep=4pt] at (0,\qy) {$\bm q$};
      \node[above left,inner sep=2.5pt] at (-\halfside,\bottom) {$G_1$};
      \node[above right,inner sep=2.5pt] at (\halfside,\bottom) {$G_2$};
      \node[above,inner sep=3pt] at (0.045,\bottom+\side) {$G_3$};
    \end{scope}
  \end{scope}

  \begin{scope}[yshift=-4.4cm]
    \node at (-2.7,0) {(b)};
    \begin{scope}[scale=0.9,shift={(-0.12227,0.09486)}]
      \coordinate (q) at (0.15090244,-0.12368875);
      \foreach \x/\y/\col in \paracenters {
        \filldraw[fill=\col!25,draw=\col!80!black] (\x,\y) circle[radius=1];
      }
      \draw[thin,densely dashed,black!70] (-0.7733965550838346,0.6339225256957329) -- (-0.0610424397653615,-1.2349144426856279) -- (1.2012407927251562,0.3164208018612398) -- cycle;
      \foreach \x/\y/\col in \paracenters {
        \draw[line width=0.5pt] (\x,\y) -- (q);
        \fill (\x,\y) circle[radius=1pt];
      }
      \draw[line width=0.5pt] (0,0) -- (\pside,0) -- (1.5*\pside,-\pside) -- (0.5*\pside,-\pside) -- cycle;
      \node[above left,inner sep=2pt] at (-0.7733965550838346,0.6339225256957329) {$\bm c_1$};
      \node[below,inner sep=3pt] at (-0.0610424397653615,-1.2349144426856279) {$\bm c_2$};
      \node[above right,inner sep=2pt] at (1.2012407927251562,0.3164208018612398) {$\bm c_3$};
    \end{scope}
    \draw[-latex,black!60,line width=0.5pt] (2.25,0) -- (3.35,0);
    \begin{scope}[xshift=6.3cm,scale=6.2,shift={(-0.18946,0.12631)}]
      \coordinate (q) at (0.15090244,-0.12368875);
      \begin{scope}
        \clip (-0.2105,-0.4163) rectangle (0.5895,0.1637);
        \foreach \x/\y/\col in \paracenters {
          \filldraw[fill=\col!25,draw=\col!80!black] (\x,\y) circle[radius=1];
        }
        \foreach \x/\y/\col in \paracenters {
          \draw[line width=0.5pt] (\x,\y) -- (q);
        }
        \draw[densely dashed,line width=0.5pt] (q) -- (0.323826,0.086585);
        \draw[densely dashed,line width=0.5pt] (q) -- (0.515752,-0.329981);
      \end{scope}
      \draw[semithick] (0,0) -- (\pside,0) -- (1.5*\pside,-\pside) -- (0.5*\pside,-\pside) -- cycle;
      \fill (0,0) circle[radius=0.35pt] node[below left,inner sep=2pt] {$\bm p_1$};
      \fill (\pside,0) circle[radius=0.35pt] node[above left,inner sep=2pt] {$\bm p_2$};
      \fill (1.5*\pside,-\pside) circle[radius=0.35pt] node[below left,inner sep=2pt] {$\bm p_3$};
      \fill (0.5*\pside,-\pside) circle[radius=0.35pt] node[below left,inner sep=2pt] {$\bm p_4$};
      \fill (q) circle[radius=0.35pt];
      \node[below left,inner sep=2pt] at (q) {$\bm q$};
      \node[above right,inner sep=2.5pt] at (0,0) {$G_1$};
      \node[below right,inner sep=2.5pt] at (0.5*\pside,-\pside) {$G_2$};
      \node[anchor=west,inner sep=1pt] at (0.338,-0.1263) {$G_3$};
    \end{scope}
  \end{scope}
\end{tikzpicture}
  \caption{The contact configurations at (a) $a=s$ and (b) $a=s'$, with the point $\bm q$. The right panels are enlargements.}
  \label{fig:contact-configurations}
\end{figure}
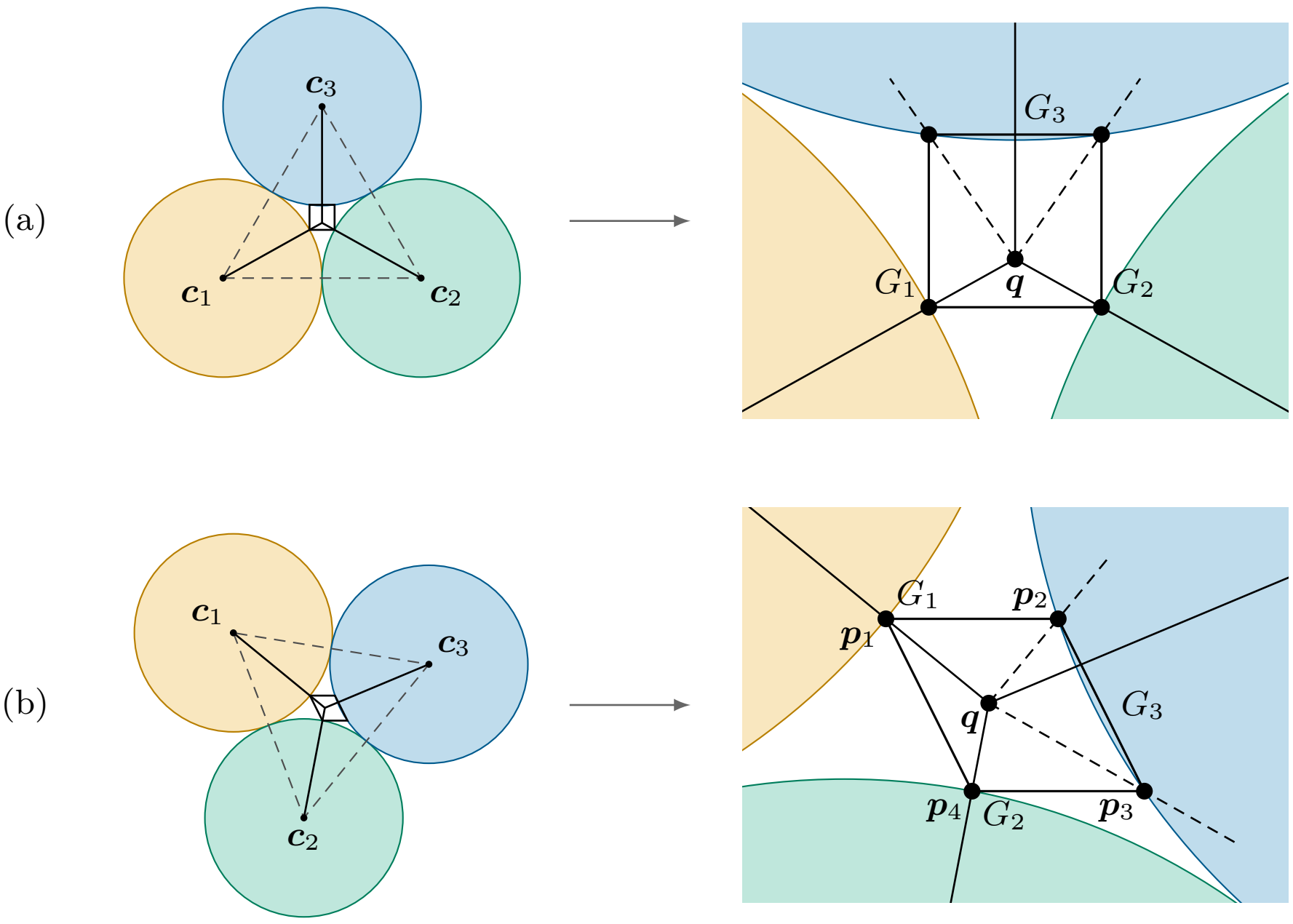

We apply Theorem~\ref{thm:contact-threshold} to the contact configuration of Figure~\ref{fig:square-gap} ($a=s$)
and to that of Figure~\ref{fig:parallelogram-gap}, right ($a=s'$).
In both configurations the three unit disks are mutually tangent, so their centers are at pairwise distance $2$.
Let $\bm c_3$ be the center of the disk with two vertices on its boundary circle and $\bm c_1,\bm c_2$ the centers of the other two disks,
and let $G_j$ be the set of vertices on the boundary circle of $B(\bm c_j)$ (Figure~\ref{fig:contact-configurations}).
Let $\bm q$ be the intersection of the ray from $\bm c_1$ through the unique point of $G_1$ and the ray from $\bm c_2$ through the unique point of $G_2$.
A computation in coordinates shows that $\bm q$ lies in the interior of the triangle $\bm c_1\bm c_2\bm c_3$ and beyond the points of $G_1$ and $G_2$,
the segment $\bm c_3\bm q$ meets the segment joining the two points of $G_3$,
and the rays from $\bm q$ through the points of $G_3$ (dashed) enter $B(\bm c_3)$ at these points.
Hence (i)--(iii) hold.

The four vertices of a square can be split among three pairwise disjoint unit disks only in such a way that two adjacent vertices lie in the same disk,
since a disk containing two opposite vertices also contains one of the other two.
Applying Theorem~\ref{thm:contact-threshold} with $\lambda=a/s$, we see that
such a split is impossible for $a\le s$ and possible when $a$ is slightly larger than $s$.
Likewise, with $\lambda=a/s'$,
the assignment of $\bm p_1$, $\bm p_4$, and $\{\bm p_2,\bm p_3\}$ to three disks is impossible for $a\le s'$ and possible when $a$ is slightly larger than $s'$.

The value of $s$ follows from the equation $\sqrt{s-s^2/4}+s+\sqrt{1-s^2/4}=\sqrt3$ of Section~\ref{sec:disjoint-upper}; that of $s'$ is determined as follows.
Let $a$ be the spacing of the contact configuration of the parallelogram.
Let $b=\sqrt5\,a/2$ be the common length of the sides $\bm p_2\bm p_3$ and $\bm p_1\bm p_4$, and $t=\sqrt{1-5a^2/16}$ the distance from $\bm c_3$ to the side $\bm p_2\bm p_3$.
Then the distances $u$ and $v$ from $\bm c_3$ to $\bm p_1$ and $\bm p_4$, respectively, satisfy
$u^2=1+3a^2/2+4at/\sqrt5$ and $v^2=1+a^2/2+4at/\sqrt5$.
The angles at $\bm c_3$ of the three triangles $\bm c_3\bm c_1\bm p_1$, $\bm c_3\bm p_1\bm p_4$, and $\bm c_3\bm p_4\bm c_2$ sum to $\pi/3$, so
\[
  \arccos\frac{u^2+3}{4u}+\arccos\frac{u^2+v^2-b^2}{2uv}+\arccos\frac{v^2+3}{4v}=\frac\pi3.
\]
The values $s=0.253141\ldots$ and $s'=0.252621\ldots$ are obtained by solving them numerically.

\section{Splitting a Cell of the Square Lattice}
\label{app:cell-split}

For the threshold $\widehat s=\sqrt{2/85}$ of Section~\ref{sec:exact-upper}, we prove that a split exists at every $a>\widehat s$.

\begin{proposition}
\label{prop:cell-split}
If $a>\widehat s$, then the four vertices of a cell of the square lattice of spacing $a$ can be covered by three or four open unit disks
whose patterns (the sets of lattice points they contain) are pairwise disjoint.
\end{proposition}

\begin{proof}
We work in the lattice coordinates of Section~\ref{sec:exact-upper}: scale by $1/a$ and consider the cell $[0,1]^2$ of the lattice $\mathbb Z^2$.
The disks then have radius $r=1/a<\sqrt{85/2}$. If $r\le1$, the four disks centered at the vertices suffice.

Let $r>1$. We call the open disks of radius $\sqrt{85/2}$ bounded by the three circles of Section~\ref{sec:exact-upper} the large disks,
and we call the vertices on the circle of a large disk its assigned vertices (Figure~\ref{fig:cell-split}).
The other vertices lie outside the circle.
As the figure shows, no two large disks share a lattice point.

\begin{figure}[htbp]
  \centering
  \input{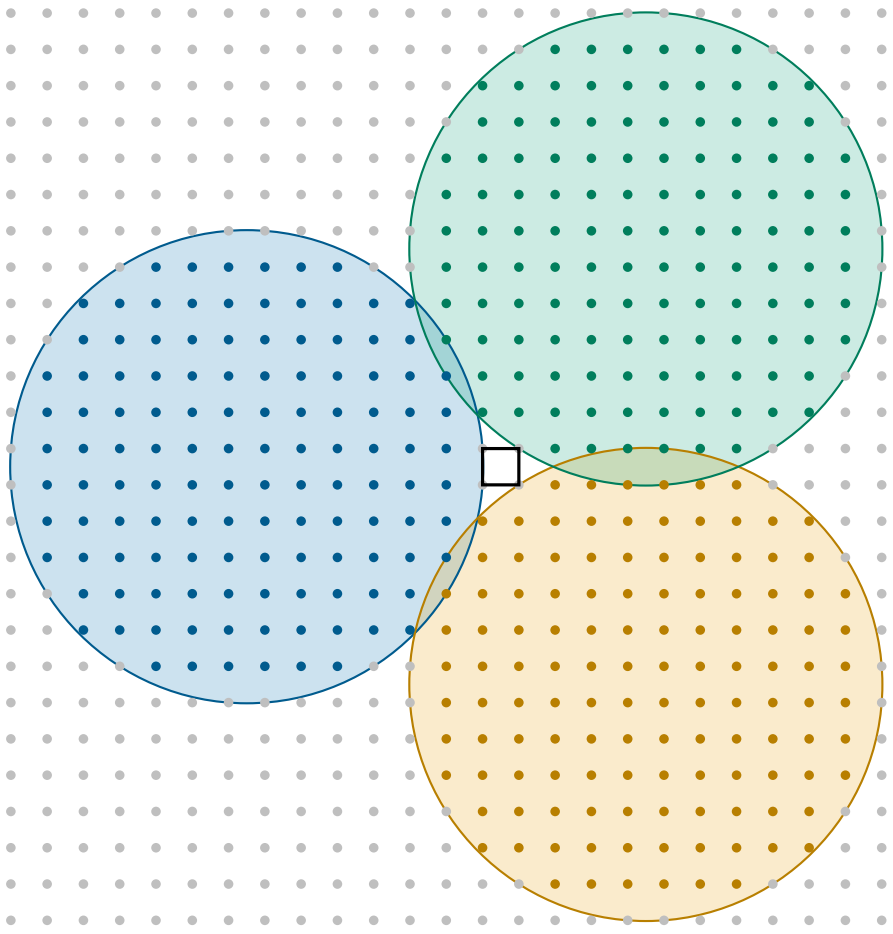}
\begin{tikzpicture}[x=0.12cm,y=0.12cm]
  \def\largecenters{-13/1/figBlue,9/-11/figOrange,9/13/figGreen}
  \pgfmathsetmacro{\largeradius}{sqrt(170)}
  \begin{scope}
    \clip (-27,-25) rectangle (23,27);
    \foreach \cx/\cy/\col in \largecenters {
      \fill[\col,fill opacity=0.2] (\cx,\cy) circle[radius=\largeradius];
    }
    \foreach \cx/\cy/\col in \largecenters {
      \draw[\col!80!black] (\cx,\cy) circle[radius=\largeradius];
    }
    \foreach \x/\y in \cellSplitLargeOther {\fill[black!25] (\x,\y) circle[radius=0.9pt];}
    \foreach \x/\y in \cellSplitLargeLeft {\fill[figBlue!80!black] (\x,\y) circle[radius=0.9pt];}
    \foreach \x/\y in \cellSplitLargeLower {\fill[figOrange!80!black] (\x,\y) circle[radius=0.9pt];}
    \foreach \x/\y in \cellSplitLargeUpper {\fill[figGreen!80!black] (\x,\y) circle[radius=0.9pt];}
  \end{scope}
  \draw[line width=0.6pt] (0,0) rectangle (2,2);
\end{tikzpicture}
  \caption{The three large disks and the lattice points they contain.}
  \label{fig:cell-split}
\end{figure}

For each large disk $D$, let $\bm c$ be its center,
let $\bm e$ be the midpoint of its two assigned vertices, or the assigned vertex itself if there is only one, and let $E=B(\bm e,1)$.
The only lattice points in $E$ are the assigned vertices.
For $0\le\tau\le1$, put $\bm x_\tau=(1-\tau)\bm c+\tau\bm e$; then
\[
  f_\tau(\bm x)=(1-\tau)\bigl(\|\bm x-\bm c\|^2-85/2\bigr)+\tau\bigl(\|\bm x-\bm e\|^2-1\bigr)
  =\|\bm x-\bm x_\tau\|^2-\rho(\tau),
\]
where $\rho(\tau)$ is a quadratic polynomial in $\tau$.
Since $\rho(0)=85/2>r^2>1=\rho(1)$, there is a $\tau$ with $0<\tau<1$ and $\rho(\tau)=r^2$, and then $B(\bm x_\tau,r)=\{\bm x:f_\tau(\bm x)<0\}$.
Each assigned vertex $\bm p$ lies on the boundary circle of $D$ and inside $E$, so $f_\tau(\bm p)<0$.
Outside $D\cup E$ both parenthesized terms are nonnegative, so every lattice point in $B(\bm x_\tau,r)$ is a lattice point in $D$ or an assigned vertex.
Since the large disks share no lattice point and contain no vertex of the cell,
the three disks $B(\bm x_\tau,r)$ have pairwise disjoint patterns and cover the four vertices.
\end{proof}

Conversely, a split at some $a<\widehat s$ gives one at $a=\widehat s$, so by the computation of Section~\ref{sec:exact-upper} no split exists for $a<\widehat s$.
Indeed, each disk of the split contains one vertex or two adjacent vertices of the cell, and the interpolation above, applied to it in place of a large disk,
shrinks it to radius $\sqrt{85/2}$ in lattice coordinates, keeping its vertices and adding no lattice points.

\section{A Limitation of Translating the Densest Packing}
\label{app:translation-limit}

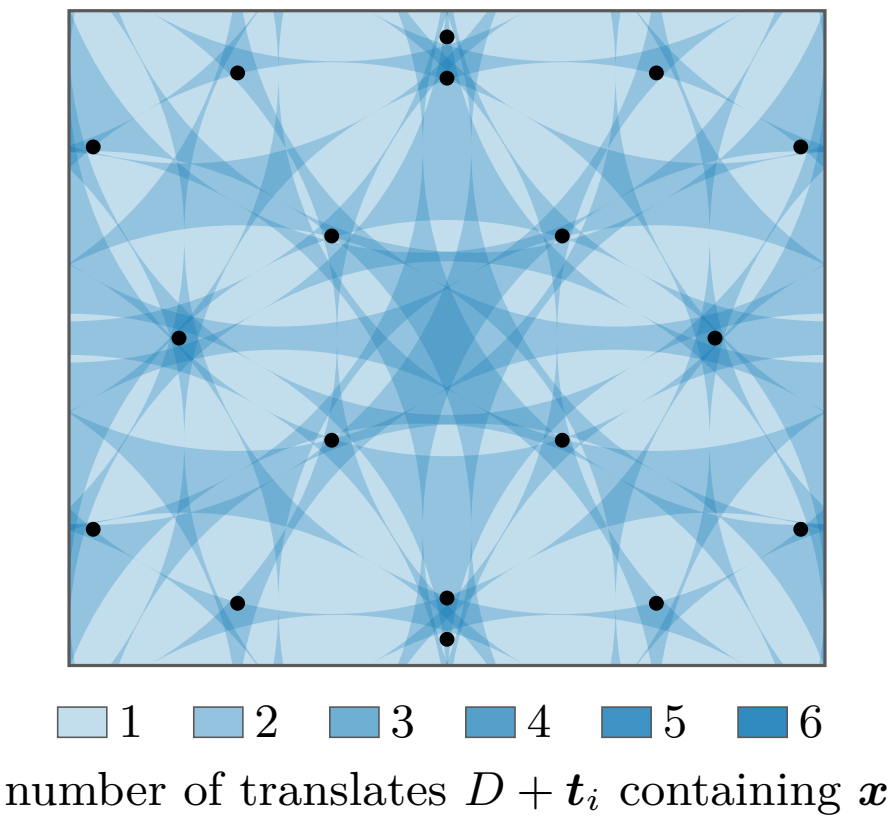
\begin{figure}[htbp]
  \centering
  \begin{tikzpicture}[x=2.5cm,y=2.5cm,font=\small]
  \pgfmathsetmacro{\h}{sqrt(3)/2}
  \def\obstructionpoints{%
    709/0, -709/0, 0/397, 0/-397, 0/460, 0/-460,
    305/156, 305/-156, -305/156, -305/-156,
    936/292, 936/-292, -936/292, -936/-292,
    554/405, 554/-405, -554/405, -554/-405}

  \begin{scope}
    \clip (-1,-\h) rectangle (1,\h);
    \foreach \x/\y in \obstructionpoints {
      \fill[figBlue,fill opacity=0.24,even odd rule]
        (-1,-\h) rectangle (1,\h)
        \foreach \m in {-2,...,2} {
          \foreach \n in {-1,0,1} {
            ({\x/1000+2*\m+\n},{sqrt(3)*\y/1000+sqrt(3)*\n}) circle[radius=1]
          }
        };
    }
  \end{scope}
  \draw[black!65,line width=0.6pt] (-1,-\h) rectangle (1,\h);

  \foreach \x/\y in \obstructionpoints {
    \fill ({\x/1000},{sqrt(3)*\y/1000}) circle[radius=1.4pt];
  }

  \begin{scope}[shift={(-1.03,{-\h-0.15})}]
    \foreach \k [count=\c from 0] in {1,...,6} {
      \foreach \l in {1,...,\k} {
        \fill[figBlue,fill opacity=0.24] ({0.36*\c},-0.04) rectangle ({0.36*\c+0.13},0.04);
      }
      \draw[black!65,line width=0.3pt] ({0.36*\c},-0.04) rectangle ({0.36*\c+0.13},0.04);
      \node[anchor=west,inner sep=2pt] at ({0.36*\c+0.13},0) {\k};
    }
    \node[anchor=north,inner sep=2pt] at (1.03,-0.1)
      {number of translates $D+\bm t_i$ containing $\bm x$};
  \end{scope}
\end{tikzpicture}
  \caption{The eighteen points $\bm t_i$ (black) in the rectangular fundamental region
    $[-1,1)\times[-\sqrt3/2,\sqrt3/2)$ of $T$, whose top and bottom edges are identified with a shift of $1$.
    The shade at $\bm x$ shows how many translates $D+\bm t_i$ contain $\bm x$, that is, how many $\bm t_i$ lie outside $S+\bm x$;
    no point is left white.}
  \label{fig:translation-limit}
\end{figure}

For the densest lattice packing $S$ of Section~\ref{sec:disjoint-lower},
we give eighteen points contained in no translate $S+\bm u$.
Let $\bm t_i=(x_i,\sqrt3\,y_i)/1000$, where $(x_i,y_i)$ are the eighteen pairs
obtained by choosing the signs independently in each of the following:
\[
\begin{array}{ccc}
(\pm709,0)&(0,\pm397)&(0,\pm460)\\
(\pm305,\pm156)&(\pm936,\pm292)&(\pm554,\pm405)
\end{array}
\]
Note that $\bm t_i=((x_i-y_i)\bm e_1+2y_i\bm e_2)/2000$, so $\bm t_i\in\mathcal G_{2000}$.
The coordinates were obtained by rounding a configuration found numerically; the claim is verified below in integer arithmetic.
On the torus $T$, let $\Delta(\bm x)=\max_{1\le i\le18}d_T(\bm x,\bm t_i)$ and $m=\min_{\bm x\in T}\Delta(\bm x)$.
We have $\bm t_i\in S+\bm u$ if and only if $d_T(\bm t_i,\bm u)<1$. Hence, if $m>1$, then for every $\bm u$ some $\bm t_i$ lies outside $S+\bm u$.
As $S=-S$ (Section~\ref{sec:disjoint-lower}), this is equivalent to the eighteen translates $D+\bm t_i$ covering $T$ (Figure~\ref{fig:translation-limit}).

For $\bm x\in\mathcal G_{2000}$, the squared distances $d_T(\bm x,\bm t_i)^2$ are computed exactly,
as rationals with denominator $2000^2$, by the distance computation of Section~\ref{sec:weights}; exhaustive evaluation (supplementary material) gives
\[
  \min_{\bm x\in\mathcal G_{2000}}\Delta(\bm x)^2=\frac{4008316}{2000^2}.
\]
The function $\Delta$ is 1-Lipschitz with respect to $d_T$, and every point of $T$ is within the covering radius $2/(\sqrt3\cdot2000)$ of $\mathcal G_{2000}$.
Consequently,
\[
  m\ge\frac{\sqrt{4008316}-2/\sqrt3}{2000}=1.000461\ldots>1.
\]

\end{document}